\documentclass[a4paper,11pt]{article}
\usepackage{jcappub} 
\makeatletter
\gdef\@fpheader{}
\makeatother
\usepackage[skip=\baselineskip]{parskip}
\usepackage{graphics}
\usepackage{subcaption}
\usepackage{url}
\usepackage[table,xcdraw,dvipsnames]{xcolor}
\usepackage[normalem]{ulem}
\usepackage{float}
\usepackage{comment}
\usepackage{hyperref}
\usepackage{orcidlink} 

\title{Photon amplification from stimulated axion decay in dark matter spikes}

\newcommand{\dfa}{Dipartimento di Fisica e Astronomia ‘G. Galilei’, Università di Padova, Via Francesco Marzolo 8, 35131 Padova, Italy}
\newcommand{\infnpd}{INFN Sezione di Padova, Via Francesco Marzolo 8, 35131 Padova, Italy}

\author[1,2]{Clemente Smarra~\orcidlink{0000-0002-0817-2830}}
\emailAdd{clemente.smarra@unipd.it}
\affiliation[1]{\dfa}
\affiliation[2]{\infnpd}

\author[1,2]{Philip S{\o}rensen~\orcidlink{0000-0003-4780-9088}}
\emailAdd{philip.soerensen@pd.infn.it}

\author[3,4,5]{Elisa Todarello~\orcidlink{0000-0001-7419-0976}}
\emailAdd{elisa.todarello@berkeley.edu}
\affiliation[3]{Leinweber Institute for Theoretical Physics, University of California, Berkeley, CA 94720, U.S.A.}
\affiliation[4]{Theoretical Physics Group, Lawrence Berkeley National Laboratory, Berkeley, CA 94720, U.S.A.}
\affiliation[5]{Universit\`a degli Studi di Torino, via P. Giuria 1, 10125 Torino, Italy}

\abstract{While spontaneous axion decay is typically negligible over cosmological timescales, the presence of a photon background can stimulate the process, which may lead to exponential photon amplification. In this work, we investigate this mechanism using Boltzmann equations, deriving the photon growth rate and demonstrating its agreement with the classical Maxwell-field description in the incoherent regime. We then explore the possibility of exponential amplification of the photon background in dense dark matter spikes surrounding black holes, showing that gravitational redshift does not necessarily prevent this mechanism, as the finite axion velocity dispersion allows photons to remain resonant over appreciable propagation distances. We find that the competition between photon amplification and axion depletion identifies a region of the axion mass-photon coupling parameter space in which a significant photon signal can reach Earth today. Finally, we provide a preliminary assessment of the observational prospects, highlighting the potential detectability of these signals.}

\begin{document}
\maketitle
\flushbottom

\section{Introduction}
Over the past few decades, axions have emerged as promising targets for physics beyond the Standard Model. Originally proposed as an elegant solution to the strong CP problem in QCD, they were soon recognized as compelling dark matter (DM) candidates~\cite{Peccei:1977, Peccei:1977b, Weinberg:1978, Wilczek:1978, Kim:1979, SHIFMAN1980493, DINE1981199, Zhitnitsky:1980tq, ABBOTT1983133, PRESKILL1983127, DINE1983137, Di_Luzio_2020}. Additionally, string theory models commonly predict light pseudoscalar fields resembling QCD axions, albeit generally unrelated to the strong CP problem~\cite{Green:1987sp,Svrcek:2006yi,Halverson:2019cmy,Demirtas:2021gsq}. Such particles are typically labeled as axion-like particles (ALPs). Throughout this work, unless otherwise specified, we adopt the word \textit{axion} to denote both the QCD axion and ALPs.

A generic feature of axions is their coupling to photons, described by the Lagrangian density
\begin{equation}
    \mathcal{L}_{a\gamma} = -\frac{1}{4}F_{\mu\nu}F^{\mu\nu} + \frac{1}{2}\partial_\mu a ~\partial^\mu a -\frac{1}{2}m_a^2 a^2 - \frac{1}{4}g_{a\gamma\gamma} a F_{\mu\nu}\tilde F^{\mu\nu}.
    \label{eq:lagr}
\end{equation}
Here, $a$ represents the axion field, while $m_a$ and $g_{a\gamma\gamma}$ denote its mass and photon coupling, respectively. Additionally, $F_{\mu\nu} = \partial_\mu A_\nu - \partial_\nu A_\mu$ is the electromagnetic field strength tensor defined in terms of the vector potential $A_\mu$, with $\tilde F^{\mu\nu}$ its dual.
While $m_a$ and $g_{a\gamma\gamma}$ are related in conventional QCD axion models, we will treat them as unrelated parameters, thereby encompassing the more general ALP scenario. The axion-photon interaction has been extensively leveraged in phenomenological studies, particularly because it allows for axion-photon conversion in the presence of an external electromagnetic background field~\cite{Maiani:1986md, Sikivie:1983, Sikivie:1985, 
Raffelt:1987im,Huang_2018,  Leroy:2019ghm,Battye:2019aco, Millar:2021gzs, Carenza:2023nck,McDonald:2023ohd, Smarra:2024vzg}. This phenomenon provides the basis for a broad range of experimental searches, which have placed stringent constraints on substantial regions of the $m_a - g_{a\gamma\gamma}$ parameter space~\cite{Anselm:1985obz,VanBibber:1987rq, Ehret:2010mh, Bahre:2013ywa, Sikivie:1983ip,Asztalos:2003px,Brun:2019lyf,vanBibber:1988ge,Armengaud:2019uso} (see the ``AxionLimits" GitHub repository~\cite{AxionLimits} for a nice visualization). 

By contrast, the decay of axions into two photons has received comparatively less attention in cosmological studies and laboratory searches. This is largely due to the extremely small perturbative decay rate, namely
\begin{equation}\label{eq:Gpert}
    \Gamma_a = \frac{g_{a\gamma\gamma}^2 m_a^3}{64\pi} \sim  7.5 \cdot 10^{-44}~\text{s}^{-1}\left(\frac{g_{a\gamma\gamma}}{10^{-10}~\text{GeV}^{-1}}\right)^2 \left(\frac{m_a}{10^{-6}~\text{eV}}\right)^3.
\end{equation}
For axion masses and couplings relevant to DM, this rate is many orders of magnitude smaller than the present-day Hubble expansion rate, $H_0 \sim 2.3 \cdot10^{-18}~\text{s}^{-1}$. Consequently, perturbative decays are typically negligible on cosmological timescales, and axions can effectively be regarded as stable DM candidates~\cite{ABBOTT1983133, PRESKILL1983127, DINE1983137}.

A particularly promising direction to overcome the suppression associated with the small perturbative decay rate is to leverage the effects of Bose-enhancement in environments where the photon phase-space density (PSD) is large~\cite{ABBOTT1983133, PRESKILL1983127}. Indeed, for a characteristic PSD $f_0$ in the two photon modes, the perturbative decay rate is enhanced by a factor $1 + 2f_0$. More importantly, photons produced by axion decay can themselves stimulate further decays, possibly leading to exponential amplification of the photon population. On cosmological scales, the efficiency of this process is significantly influenced by the expansion of the Universe and by the properties of the surrounding plasma~\cite{ABBOTT1983133, PRESKILL1983127, DINE1981199, Lee:2000, Carenza_2020, Alvarez:2020}. In local astrophysical environments, where cosmological expansion can be neglected, stimulated decay has been explored as a potential source of electromagnetic signatures from dense axion configurations, including axion stars and superradiant clouds around rotating black holes~\cite{Tkachev:1987cd, Hertzberg_2018,Levkov:2020txo, Chen:2023jki, Escudero_2024, Rosa_2018,Blas:2020nbs}. Another class of proposals relies on external radio emission to induce the decay of ambient axion DM, giving rise to potentially observable signals~\cite{Caputo_2018, Caputo_2019, Ayad:2020fzc, Arza:2019b, Arza:2021nec,Arza:2021zqc,Buen-Abad:2021qvj, Sun:2021oqp,Todarello:2023xuf,Sun:2024, Ghosh:2020hgd, Dev:2023ijb, Guo:2024oqo,Yang:2025yvh,Li:2025wwl}. Similar mechanisms have also motivated laboratory-based searches~\cite{An_2026, Liu:2025fvn}.

From a theoretical perspective, stimulated axion decay can be described through two complementary approaches, which appear at first to yield different predictions for the efficiency of photon amplification. In a classical-field description, the axion background modifies Maxwell's equations and acts as a periodic driving term for the electromagnetic field. For a coherent axion configuration, the equations governing the photon modes can be reduced to Mathieu-type equations, exhibiting a parametric instability~\cite{Carenza_2020, Alvarez:2020, Hertzberg_2018}. The corresponding exponential growth exponent depends linearly on the axion-photon coupling.
Alternatively, one may adopt a kinetic description based on Boltzmann equations, in which the evolution of the axion and photon PSDs is determined by the collision integrals of the relevant processes~\cite{Caputo_2019, Li:2025wwl}. Since these collision terms involve the squared matrix element, the associated amplification rate is instead expected to exhibit a quadratic dependence on the coupling.

The origin of these seemingly incompatible scalings was recently clarified in a companion work~\cite{Smarra:2026oxa}, which identified the coherence of the axion field as the key ingredient distinguishing the two regimes. A realistic axion field generally contains a distribution of momentum modes, whose relative phases progressively decorrelate. For a nonrelativistic axion population with velocity dispersion $v_0$, this introduces a characteristic spatial coherence length $L_{\mathrm{coh}} \sim (m_av_0)^{-1}$.
Whether the photon amplification follows the Mathieu or kinetic behavior is then determined by the competition between this coherence length and the characteristic amplification length. If the latter is shorter than the former, the usual parametric resonance treatment follows, and the growth exponent is indeed linear in $g_{a\gamma\gamma}$. In the opposite limit, the photon propagates through several effectively uncorrelated domains before undergoing substantial amplification. The loss of phase correlations prevents the different axion momentum components from contributing coherently to the growth of the electromagnetic field. Nevertheless, their cumulative effect can still produce exponential amplification, now characterized by a growth exponent proportional to $g_{a\gamma\gamma}^2$. These two limiting behaviors are conventionally referred to as the \textit{coherent} and \textit{incoherent} regimes, respectively. 

The transition between the two regimes is controlled by the dimensionless parameter~\cite{Smarra:2026oxa}
\begin{equation}\label{eq:tildeTheta}
\tilde{\Theta} \equiv \frac{g_{a\gamma\gamma}\sqrt{\rho_a}}
{2\sqrt{2}~m_a v_0} = 6.3 \times 10^{-14} \left(\frac{g_{a\gamma\gamma}}{10^{-10}~\mathrm{GeV}^{-1}}\right)
\left(\frac{\rho_a}{0.4~\mathrm{GeV}/\mathrm{cm}^3}\right)^{1/2}
\left(\frac{10^{-6}~\mathrm{eV}}{m_a}\right)
\left(\frac{10^{-3}}{v_0}\right),
\end{equation}
where $\rho_a$ is the axion energy density, normalized to the reference local DM density $\rho_{\mathrm{DM}} \equiv 0.4~\mathrm{GeV}/\mathrm{cm}^3$. The coherent and incoherent regimes correspond to $\tilde{\Theta}\gg 1$ and $\tilde{\Theta}\ll 1$, respectively. For typical parameters of virialized Galactic DM, the above estimate gives $\tilde{\Theta}\ll 1$, indicating that photon amplification is expected to occur predominantly in the incoherent regime. We will therefore focus on this limit throughout our analysis, commenting explicitly on the validity of this assumption whenever necessary.

In Ref.~\cite{Smarra:2026oxa}, stimulated axion decay was investigated within a classical-field framework based on the modified Maxwell equations. In the present work, we adopt the complementary kinetic approach, describing the evolution of the axion and photon populations through Boltzmann equations. We show that this treatment also leads to exponential photon amplification, recovering the characteristic behavior found in the incoherent regime of Ref.~\cite{Smarra:2026oxa}.
We then explore the phenomenological implications of this mechanism by considering, as a representative astrophysical application, DM spikes surrounding black holes (BHs)~\cite{Gondolo_1999, Ullio_2001, Sadeghian:2013laa, Ferrer_2017, Bertone:2024, Bertone_2025}. If present, these structures can host extremely high DM densities, potentially enhancing the detectable photon signal. Moreover, they are characterized by a non-negligible DM velocity dispersion, making them particularly suitable for studying amplification in the Boltzmann/incoherent regime. An additional advantage of these localized systems is that cosmological expansion can be neglected during the amplification process, so that photons are not continuously redshifted away from the resonance by the expansion of the Universe.
Despite the considerable attention devoted to DM spikes, their formation and long-term survival remain subject to significant astrophysical uncertainties~\cite{Ullio_2001, Bertone:2024, Bertone_2025, Caiozzo:2025mye, Herrera:2026, Sharpe:2026}. In particular, their density profiles depend sensitively on the formation history of the central BH and on subsequent dynamical processes, which may substantially modify or even disrupt the original spike. While acknowledging these uncertainties, we adopt the original Gondolo-Silk (GS) prescription as a benchmark model, owing to its simple analytical form~\cite{Gondolo_1999}.
Different assumptions about the formation and evolution of DM spikes could lead to quantitatively different predictions for the resulting photon signals. Nevertheless, the framework developed here is not tied to this particular choice of density profile and can, in principle, be extended to other astrophysical environments. Our analysis should therefore regarded as a first step towards assessing the potential of dense, virialized DM configurations as probes of stimulated axion decay. We aim to establish the relevant formalism and identify the quantities governing photon amplification, rather than provide definitive observational forecasts. A more realistic assessment of the detection prospects, incorporating detailed astrophysical modeling and more accurate numerical simulations, is left for future work.

The paper is organized as follows. In Sec.~\ref{sec:boltz}, we introduce the Boltzmann transport equations governing stimulated axion decay and derive the evolution equation for the photon PSD along individual photon trajectories, also referred to as \textit{rays}. The resulting equation can be expressed in terms of a kernel that encodes the contribution of axion decays to photon amplification and determines the local exponential growth rate. In Sec.~\ref{sec:kernev}, we evaluate this kernel for different axion PSDs. We first consider the idealized case of zero-momentum axions, which exhibits a singular behavior associated with the vanishing dispersion velocity. We then turn to a more realistic Maxwell-Boltzmann (MB) velocity distribution, showing that the finite axion velocity dispersion regularizes this divergence and yields a finite amplification rate. Remarkably, the resulting kernel is found to be exactly twice the growth exponent obtained in Ref.~\cite{Smarra:2026oxa} in the incoherent regime. This factor of two can be traced back to the different quantities evolved in the two approaches: while the classical-field treatment follows the electromagnetic field amplitude, the Boltzmann description directly tracks the photon PSD, which is quadratic in the field amplitude. We thus find that, in the incoherent regime, the Boltzmann and classical-field approaches predict the same exponential amplification of the photon population. This agreement establishes one of the main results of this work.

Having established the kinetic framework, in Sec.~\ref{sec:prof} we investigate whether stimulated decay can lead to appreciable photon amplification in realistic astrophysical environments. Since the growth rate depends explicitly on the axion density, we consider progressively more concentrated DM distributions to assess the conditions required for significant amplification. We begin with a homogeneous and isotropic DM environment, finding that the typical local Galactic DM density is insufficient to produce an appreciable enhancement of the photon population over Galactic distances. We then examine a cuspy Navarro-Frenk-White (NFW) profile~\cite{Navarro_1996, Navarro_1997}, arguing on heuristic grounds that its density enhancement is still too moderate to sustain significant amplification. This motivates us to consider the much steeper DM distributions expected in spikes surrounding BHs. After briefly reviewing the GS model, we evaluate the amplification kernel within a DM spike, obtaining the corresponding evolution equation for the photon PSD along a ray.
Although the cosmological redshift is negligible, photons propagating away from the central BH still experience gravitational redshift, which may shift their frequencies outside the resonance band and thereby suppress stimulated axion decay. In Sec.~\ref{sec:detuning}, we investigate the impact of this effect on photon amplification. In particular, we argue that the relevant condition is whether gravitational redshift can drive photons outside the frequency range supported by the axion momentum distribution before significant amplification takes place. As long as photons remain within a region of appreciable axion PSD, indeed, stimulated decay can continue, whereas amplification becomes inefficient once they are shifted into regions where the axion population is sufficiently suppressed. 
In Sec.~\ref{sec:back}, we address the backreaction of stimulated decay on the axion population. Indeed, sufficiently efficient photon production can lead to substantial axion depletion, potentially modifying the initial DM density profile. Under a set of simplifying assumptions, we derive a coupled system of integro-differential equations governing the evolution of the axion density and photon PSD. We then solve this system numerically to determine the resulting photon signal from the BH spike and its PSD as observed at Earth. 
Finally, in Sec.~\ref{sec:detect}, we investigate the observational prospects of such a signal, estimating its detectability with current and future radio telescopes. The paper is complemented by a series of technical appendices.

\section{Boltzmann transport equations}\label{sec:boltz}
We describe axion decay into two photons, $a\leftrightarrow \gamma\gamma$, in the incoherent regime, where the kinetic treatment based on Boltzmann equations is appropriate. We neglect other interactions, such as axion self-interactions, and work initially in flat spacetime. Let $f_a(\vec p_a,\vec x,t)$ and $f_\gamma(\vec p_i,\vec x,t)$, with $i = 1,2$, denote the axion and photon PSDs, such that $p_a = (E_a, \vec{p}_a)$ and $p_i = (E_i, \vec{p}_i)$ denote the axion and photon four-momenta, respectively.
To avoid cluttering the notation, we generally omit their explicit spacetime dependence, writing $f_a(\vec{p}_a)$ or simply $f_a$ instead of $f_a(\vec{p}_a, \vec{x}, t)$, unless the full form is needed for clarity. The evolution of the PSDs is described by the coupled Boltzmann transport equations~\cite{Kolb:1990vq}
\begin{align}
 (\partial_t+\vec v_a\cdot\nabla_{\vec x})f_a(\vec p_a)
     &=\mathcal C_a\left[f_a(\vec{p}_a)\right],\label{eq:fa}\\
 (\partial_t+\hat p_1\cdot\nabla_{\vec x})f_\gamma(\vec p_1) 
     &=\mathcal C_\gamma\left[f_\gamma(\vec{p}_1)\right],
     \label{eq:fg}
\end{align}
where the collision terms read
\begin{align}
    &\mathcal{C}_a \left[f_a(\vec{p}_a)\right] =-\frac{1}{2E_a}\frac{1}{2}\int d\Pi_1 d\Pi_2 (2\pi)^4 \delta^4(p_a - p_1 - p_2 )|\mathcal{M}_0|^2 \mathcal{B}\left[f_a(\vec{p}_a), f_\gamma(\vec{p}_1), f_\gamma(\vec{p}_2)\right] \label{eq:ca},\\
    & \mathcal{C}_\gamma \left[f_\gamma(\vec{p}_1)\right] = \frac{1}{2E_1}\frac{1}{2}\int d\Pi_a d\Pi_2 (2\pi)^4 \delta^4(p_a - p_1 - p_2 )|\mathcal{M}_0|^2 \mathcal{B}\left[f_a(\vec{p}_a), f_\gamma(\vec{p}_1), f_\gamma(\vec{p}_2)\right]\label{eq:cg},
\end{align}
with 
\begin{equation}
    \mathcal{B}\left[f_a(\vec{p}_a), f_\gamma(\vec{p}_1), f_\gamma(\vec{p}_2)\right] = \left[f_a(\vec{p}_a)\left(1 + f_\gamma(\vec{p}_1)\right) \left(1 + f_\gamma(\vec{p}_2)\right) -  f_\gamma(\vec{p}_1) f_\gamma(\vec{p}_2)\left(1 + f_a(\vec{p}_a)\right) \right]\label{eq:B}.
\end{equation}
	As is conventional in Boltzmann transport equations, the coordinates describe the evolution of the distribution functions. The notation $\vec{v}_a \equiv \partial \vec{x}_a / \partial t$, evaluated at phase-space coordinates $t,\vec{x},\vec{p}$, is then understood to describe the trajectory of the fluid element starting from that point in phase space.
The quantity
\begin{equation}\label{eq:ME}
|\mathcal{M}_0|^2 = 2~g_{a\gamma\gamma}^2(p_1\cdot p_2)^2 = \frac{1}{2}g_{a\gamma\gamma}^2m_a^4
\end{equation}
is the squared matrix element for the process $a \leftrightarrow \gamma \gamma$, summed over final photon polarizations, and $d\Pi_i = d^3\vec{p}_i /[(2\pi)^32E_i]$ denotes the Lorentz-invariant phase- space measure for the species $i = a, 1, 2$. The axion velocity is indicated by $\vec{v}_a$, while the unit vector identifying the photon propagation is labeled by $\hat{p}_1$.
We assume equal occupation of the two photon polarizations, so $f_\gamma$ is the PSD \textit{per polarization}; this accounts for the extra factor $1/2$ in $\mathcal C_\gamma$. The factor $1/2$ in $\mathcal C_a$ instead avoids double counting identical final-state photons.

The PSDs are related to the corresponding number densities through
\begin{equation}
    n_i = g_i\int\frac{d^3\vec{p}_i}{(2\pi)^3} f_i(\vec{p}_i),
    \label{eq:dens}
\end{equation}
where $g_i$ stands for the number of internal degrees of freedom of the species $i$. We recall $g_a = 1$, while $g_\gamma = 2$. 
The collision operators $\mathcal{C}_a, \mathcal{C}_\gamma$ in Eqs.~\eqref{eq:ca}-\eqref{eq:cg} encode the evolution of axions and photons through decay and inverse-decay processes, with the effects of Bose-enhancement contained in the quantity $\mathcal{B}$ defined in Eq.~\eqref{eq:B}.
Specifically, the first term describes spontaneous and stimulated emission, whereas the second accounts for the inverse decay.
In principle, the Boltzmann transport equations should be complemented with an additional term accounting for the gravitational potential~\cite{Kolb:1990vq}. 
Although gravity is not explicitly incorporated into the transport equations
considered here, we discuss its effects heuristically in Sec.~\ref{sec:detuning}.
A full treatment including gravity would nevertheless be necessary for precise numerical simulations.

We introduce several simplifying assumptions: firstly, we assume that $f_a(\vec{p}_a) \gg f_\gamma(\vec{p}_1), f_\gamma(\vec{p}_2)$. Thus, Eq.~\eqref{eq:B} reduces to 
\begin{equation}
    \mathcal{B}\left[f_a(\vec{p}_a), f_\gamma(\vec{p}_1), f_\gamma(\vec{p}_2)\right] \sim f_a(\vec{p}_a)\left(1 + f_\gamma(\vec{p}_1) + f_\gamma(\vec{p}_2)\right).
    \label{eq:Bsimp}
\end{equation}
For an axion DM halo with typical velocity dispersion $v_0 \sim 10^{-3}$, the axion PSD can be estimated as
\begin{equation}
    f_a(\vec{p}_a) \sim \frac{n_a}{(m_av_0)^3} \sim 3\cdot 10^{27} \left(\frac{\rho_a}{ 0.4 \, \text{GeV}/\text{cm}^3}\right)\left(\frac{10^{-6}\, \text{eV}}{m_a}\right)^4\left(\frac{10^{-3}}{v_0}\right)^3,
    \label{eq:faest}
\end{equation}
where we have used $\rho_a = m_a n_a$ and normalized the estimate to the benchmark value of the local DM density. If the photon PSD becomes comparable to the typical axion PSD estimated above, the approximation in Eq.~\eqref{eq:Bsimp} breaks down, and inverse decays,  $\gamma + \gamma \rightarrow a$, can no longer be neglected. 
In the following, we neglect inverse-decay contributions to simplify the analytical treatment,
bearing in mind that the validity of this approximation depends on the physical regime under consideration.

We now specialize to individual photon rays. To this end, we consider Eq.~\eqref{eq:fg} for a fixed photon momentum $\vec{p}_1$, and choose the coordinate system such that $\vec{p}_1$ points along the $x$-axis. Consider a photon initially located at $(x_i, t_i)$ and propagating in the positive $x$-direction. We parametrize its trajectory using an affine parameter $\lambda$, such that
\begin{equation}
\begin{split}
    &x(\lambda) = x_i + c\lambda, \\
    &t(\lambda) = t_i + \lambda.
\end{split}\label{eq:traj}
\end{equation}
Along this trajectory, the total derivative of the photon PSD takes the form:
\begin{equation}
    \frac{d}{d\lambda}f_\gamma(\vec{p}_1,\lambda) =
    (\partial_t + c\,\partial_x)f_\gamma(\vec{p}_1,\lambda) ,
    \label{eq:dlambda}
\end{equation}
which coincides with the left-hand side of the Boltzmann equation in Eq.~\eqref{eq:fg}. 
Combining this relation with the approximation in Eq.~\eqref{eq:Bsimp}, Eq.~\eqref{eq:fg} can be rewritten as
\begin{align}
\frac{d}{d\lambda}f_\gamma( \vec{p}_1, \lambda) = &\frac{1}{4E_1}\int d\Pi_a d\Pi_2 (2\pi)^4 \delta^4(p_a - p_1 - p_2 )|\mathcal{M}_0|^2  \notag\\
    &\times \left[ f_a( \vec{p}_a,\lambda)\left(1 + f_\gamma(\vec{p}_1, \lambda) +f_\gamma(\vec{p}_2, \lambda) \right)\right].\label{eq:fgl}
\end{align}
Here, all PSDs are evaluated along the trajectory in Eq.~\eqref{eq:traj}. Equation~\eqref{eq:fgl} thus describes the evolution of the photon PSD along a given ray, accounting for the amplification induced by Bose-enhanced axion decays. 
In order to evaluate the integral in Eq.~\eqref{eq:fgl} analytically, we introduce a number of simplifying assumption. First, as we are interested in DM, we restrict to non-relativistic axions. Second, we assume an isotropic photon background characterized by an initial PSD $f_0$, which we take to be constant over the energy bandwidth set by the axion dispersion velocity. We will argue below Eq.~\eqref{eq:fgsollambda} that relaxing the assumption of isotropy is not expected to significantly affect our results. Finally, focusing on photons propagating along the direction $\vec{p}_1$, we assume that only their PSD is efficiently enhanced. In particular, we write
\begin{equation}
    f_\gamma(\vec{p}_1,\lambda) = f_0+\tilde f_\gamma(\vec p_1,\lambda)\, ,\qquad 
    f_\gamma(\vec{p}_2,\lambda) \approx f_0\,,
\end{equation}
with the initial condition $f_\gamma(\vec p_1,0) = f_0 $.
This approximation allows us to obtain an analytical solution while providing a conservative estimate ot the photon amplification. Indeed, accounting for the simultaneous growth of $f_\gamma(\vec{p}_2,\lambda) $ would further enhance the stimulated decay and, consequently, the resulting photon signal, thereby strengthening our conclusions. A fully self-consistent treatment is left for future work.~\footnote{For homogeneous and isotropic DM density and initial PSD $f_0$, all propagation directions would experience identical amplification. In this limit, one could thus take $f_\gamma(\vec{p}_2,\lambda) = f_0+\tilde f_\gamma(\vec p_1,\lambda)$. As can be seen from Eq.~\eqref{eq:fgt}, this would increase the growth exponent by a factor of two. However, as we will especially deal with spatially inhomogeneous DM density distributions, we avoid this approximation, which would otherwise lead to an overestimate of the observable signal. Furthermore, our treatment can readily be generalized to accommodate an anisotropic, direction-dependent initial $f_0$.}
Under these assumptions, Eq.~\eqref{eq:fg} reduces to 
\begin{align}
    &\frac{d}{d\lambda}\tilde f_\gamma( \vec{p}_1, \lambda) = \left(1 + 2 f_0 +  \tilde f_\gamma(\vec{p}_1, \lambda) \right) K(\vec{p}_1,\lambda),
    \label{eq:fgt}
\end{align}
where we have introduced  the \textit{kernel}
\begin{equation}
     K (\vec{p}_1, \lambda) \equiv  \frac{1}{4E_1}\int d\Pi_a d\Pi_2 (2\pi)^4 \delta^4(p_a - p_1 - p_2 )|\mathcal{M}_0|^2  f_a(\vec{p}_a, \lambda).
\label{eq:kernel}
\end{equation}
With the initial condition $f_\gamma(\vec p_1,0) = f_0$, the solution to Eq.~\eqref{eq:fgt} reads
\begin{align}
     \tilde f_\gamma(\vec{p}_1, \lambda) &= (1 + 2f_0) \left[ e^{\int_0^\lambda K(\vec{p}_1, \nu )\,d\nu} -1 \right] = (1 + 2f_0)\int_0^\lambda ds\, K(\vec{p}_1,s)e^{\int_s^\lambda K(\vec{p}_1, \nu )\,d\nu}.\label{eq:fgsollambda}
\end{align}
The interpretation of Eq.~\eqref{eq:fgsollambda} is straightforward: at each value of the affine parameter $0\leq s\leq \lambda$, an amount $K( \vec{p}_1, s ) (1  + 2f_0)$ of photons is produced, which is then enhanced along the remaining trajectory.

Before continuing, let us make a remark on the assumed isotropy of the photon background. In deriving Eq.~\eqref{eq:fgsollambda}, we have taken the background $f_0$ to be independent of the photon propagation direction. A natural question is whether deviations from isotropy can significantly affect the resulting amplification.
To this end, consider the extreme case in which the initial photon background is populated exclusively along the direction $\vec{p}_1$, such that  $f_0(\vec{p}) = 0~ \forall\, \vec{p}\neq \vec{p}_1 $. In this limit, the contribution associated with $f_\gamma(\vec{p}_2, \lambda)$ in Eq.~\eqref{eq:fgl} vanishes, removing one of the Bose-enhancement terms. Consequently, the prefactor $(1 + 2f_0)$ in Eq.~\eqref{eq:fgsollambda} is reduced to $(1 + f_0)$. 
Thus, even in this extreme configuration, anisotropy modifies the amplitude of the amplified photon PSD by at most an $\mathcal{O}(1)$ factor, provided that the initial background has nonzero occupation along the direction $\vec{p}_1$.  
Crucially, the exponential growth is governed entirely by the kernel $K(\vec{p}_1, \lambda)$ and is independent of  $f_0$. Hence, even in the absence of an initial photon background, i.e. $f_0 =0$, the instability persists with the same characteristic growth exponent, albeit with a smaller prefactor.

So far, we have followed the evolution of the photon PSD along a prescribed
ray. From an observational perspective, however, the relevant quantity is the photon distribution
evaluated at a fixed spacetime point $(\bar x,\bar t)$, corresponding, for instance,
to the location of an observer on Earth at a given observation time. Choosing $t_i = 0$ as an arbitrary origin of time, the photon trajectory reaching $(\bar x, \bar t)$ is parametrized by
\begin{equation}
\begin{split}
    &x(\lambda) = \bar x - c\left( \bar t  - \lambda\right), \\
    &t(\lambda) =  \lambda.
\end{split}\label{eq:trajfix}
\end{equation}
This description is valid as long as the photon trajectory can be extended freely throughout the region of interests. If instead photon propagation is restricted by a spatial boundary at $x_{\mathrm b}$, the relevant portion of the trajectory begins either at the
initial time $t=0$ or when the ray crosses the boundary, whichever occurs later. In this case, the trajectory can be written as
\begin{equation}
\begin{split}
    &x(\lambda) = \bar x - c\left[ (\bar t - t_i) - \lambda\right], \\
    &t(\lambda) = t_i + \lambda,
\end{split}\label{eq:trajcomp} \qquad t_i = \max\left\{0, \bar t - \frac{\bar x - x_\text{b}}{c}\right\}.
\end{equation}
The photon PSD at $(\bar x, \bar t)$ is therefore given by 
\begin{equation}
    \tilde f_\gamma(\vec{p}_1, \bar x, \bar t) = 
    \left( 1 + 2f_0\right)\left[e^{\int_0^{\bar\lambda} K(\vec{p}_1, \nu)\, d\nu}-1 \right],\label{eq:fgbar}
\end{equation}
integrated along the trajectory \eqref{eq:trajcomp}, up to $\bar\lambda = \bar t - t_i$. Equation~\eqref{eq:fgbar} provides the starting point for estimating the photon amplification associated with a given line of sight. In the following section, we evaluate the kernel $K(\vec{p}_1,\lambda)$ and investigate its dependence on the underlying axion DM distribution.

\section{Photon amplification kernel}\label{sec:kernev}
In this section, we evaluate the kernel defined in Eq.~\eqref{eq:kernel}. 
First, we consider zero-momentum axions, for which the amplification kernel exhibits a formal singularity.
Then, we generalize to non-relativistic axions with finite momentum, where such divergence is cut off by the dispersion velocity.

\subsection{Zero-momentum axions}\label{subsec:zm}
We begin by considering the limiting case of a perfectly cold axion population, in which all axions possess zero momentum. Such a population, with number density $n_a$, is described by the PSD
\begin{gather}
	f_a(\vec{p}_a) = (2\pi)^3 n_a ~\delta ^3(\vec{p}_a).
	\label{eq:inffa-short}
\end{gather}
Substituting this expression into the kernel definition in Eq. \eqref{eq:kernel} and explicitly performing the momentum integrals, we obtain
\begin{equation}
	K(\vec{p}_1, \lambda) = \frac{2\pi^2}{E_1^2}n_a\Gamma_a\delta\left(E_1 - \frac{m_a}{2}\right) = \frac{\pi}{8}g_{a\gamma\gamma}^2 m_an_a\delta\left(E_1 - \frac{m_a}{2}\right),
	\label{eq:dfg-short}
\end{equation}
where the spontaneous decay of axions into two photons $\Gamma_a$ reads
\begin{equation}
    \Gamma_a = \frac{1}{2m_a} \frac{1}{2!}\int d\Pi_1 d\Pi_2 (2\pi)^4 \delta^4(p_a -p_1 - p_2 )|\mathcal{M}_0|^2 = \frac{g_{a\gamma\gamma}^2 m_a^3}{64\pi}.
    \label{eq:gamma}
\end{equation}
At first sight, Eq.~\eqref{eq:dfg-short} is very puzzling: the kernel exhibits a singularity at $E_1=m_a/2$ which, through Eq.~\eqref{eq:fgt}, formally implies a divergent derivative of the photon PSD evaluated along the ray. However, this behavior is a consequence of considering a perfectly cold axion population. In fact, the requirement of a non-vanishing number density $n_a$ concentrated in an infinitesimal region of momentum space implies that the PSD in Eq.~\eqref{eq:inffa-short} formally diverges. Therefore, the singularity can be understood as arising from the infinitely large PSD of the zero-momentum axion state.

It is important to remark that this does not imply an infinite physical photon growth rate. Indeed, in the limit $v_0\to0$, the coherence parameter $\tilde\Theta$ in Eq.~\eqref{eq:tildeTheta} diverges, and the system enters the coherent regime, where the Boltzmann description adopted here is no longer applicable. In this regime, the classical-field approach based on the modified Maxwell equations yields a finite growth rate, as discussed in Ref.~\cite{Smarra:2026oxa}. As we shall see in the next subsection, introducing a finite momentum dispersion regularizes the singularity in the amplification kernel.

\subsection{Finite momentum dispersion}
For an axion population with finite non-relativistic momentum, the $\delta$-function distribution in Eq.~\eqref{eq:inffa-short} is broadened, resulting in a corresponding broadening of the kernel. In particular, for a characteristic axion momentum dispersion $m_av_0$, we heuristically have
\begin{equation}
    \delta \left(E_1 - \frac{m_a}{2}\right) \sim \frac{1}{m_a v_0},
    \label{eq:sim}
\end{equation}
assuming the axion PSD to be approximately constant over the relevant momentum range.
This intuitive estimate can be formally recovered, up to an $\mathcal{O}(1)$ numerical factor, by replacing the $\delta$-function distribution in Eq. \eqref{eq:inffa-short} with a uniform ball profile proportional to $\propto \Theta(m_a v_0/2  - |\vec{p_a}|)$.
Substituting Eq.~\eqref{eq:sim} into Eq.~\eqref{eq:dfg-short}, we obtain the approximate kernel
\begin{equation}
    K(\vec{p}_1,\lambda) \sim \frac{\pi}{8} \frac{g_{a\gamma\gamma}^2 n_a(\lambda)}{v_0},
    \label{eq:know}
\end{equation}
for photon energies within the relevant energy range. In the following, we specialize to the benchmark MB distribution:
\begin{equation}
    f_a(\vec{p}_a) = \frac{(2\pi)^{3/2} n_a}{(m_a^2 v_0^2)^{3/2}} \exp \left(-\frac{|\vec p_a|^2}{2m_a^2 v_0^2}\right).
    \label{eq:favir}
\end{equation}
As shown in detail in Appendix \ref{sec:gen}, performing the explicit integration over the phase-space variables yields, at the center of the line width,
\begin{equation}
    K(\vec{p}_1, \lambda) = \frac{\sqrt{2\pi}}{8} \frac{g_{a\gamma\gamma}^2 n_a(\lambda)}{v_0}.
    \label{eq:kfinm}
\end{equation}
Remarkably, the simple estimate in Eq.~\eqref{eq:know} reproduces both the parametric dependence and, up to a modest numerical difference, the normalization obtained from the more accurate calculation involving the MB distribution.
Notably, our result agrees with the Maxwell-based treatment developed in the companion paper~\cite{Smarra:2026oxa}. In particular, Ref.~\cite{Smarra:2026oxa} finds that, in the incoherent regime, the exponential growth rate of the photon field amplitude is precisely half the kernel obtained in Eq.~\eqref{eq:kfinm}. This factor of two is expected, since the Maxwell-based approach follows the evolution of the field amplitude, whereas our Boltzmann treatment describes the photon PSD, which is proportional to the squared field amplitude, $f_\gamma\propto |A_\gamma|^2$. Consequently, the growth exponent of the PSD is twice that of the field amplitude. Furthermore, in agreement with Ref.~\cite{Smarra:2026oxa}, the growth rate in the incoherent regime is largely insensitive to the specific form of the axion velocity distribution. While different distributions can modify the numerical prefactor and the detailed spectral dependence of the amplification, the characteristic scaling with $g_{a\gamma\gamma}^2$, $n_a$, and the inverse of the associated velocity dispersion remains unchanged. 
We remark that the velocity dispersion $v_0$ may vary spatially. In this case, assuming that the local axion velocity distribution retains the MB form considered above, we can generalize Eq.~\eqref{eq:kfinm} by replacing $v_0$ with $v_0(\lambda)$.

Having determined the kernel for a MB distribution, we can now substitute it into Eq.~\eqref{eq:fgbar} to obtain the photon PSD $\tilde f_\gamma(\vec{p}_1, \bar x, \bar t)$. To complete the calculation, we must specify the profile of the axion DM number density $n_a$, which we discuss in the following section.

\section{Photon amplification in dark matter environments}\label{sec:prof}

Having computed the kernel in Eq.~\eqref{eq:kfinm} for the benchmark MB distribution in Eq.~\eqref{eq:favir}, we now specify the axion DM density profile to obtain explicit solutions of Eq.~\eqref{eq:fgbar}. As discussed in the introduction, we are particularly interested in localized DM structures characterized by a non-negligible velocity dispersion, which allow us to study amplification in the Boltzmann/incoherent regime.
We begin in Sec.~\ref{subsec:hom} by considering the simplest case of a homogeneous and isotropic density profile, which serves as a useful benchmark for our analysis. We show that achieving significant exponential amplification requires extremely high axion densities extending
over large spatial regions, even for axion-photon couplings approaching current experimental upper bounds. Such conditions are generally difficult to realize in astrophysical environments. We therefore consider more realistic density distributions, starting with the cuspy NFW profile, which, however, remains too ``shallow" to support substantial amplification. The presence of a supermassive BH (SMBH) at the center of a DM halo, however, can significantly modify the inner DM distribution relative to the standard NFW profile.
In particular, it may lead to the formation of a steep DM \textit{spike}, as shown in the seminal Ref.~\cite{Gondolo_1999}, whose enhanced central density could make exponential photon enhancement effective. We investigate this possibility in Sec.~\ref{subsec:spike}, focusing for concreteness on $\text{Sgr A}^*$, the SMBH at the center of the Milky Way. Although our quantitative results are presented for $\text{Sgr A}^*$, the framework developed here can be readily extended to other BH environments, as long as they satisfy the conditions of Ref.~\cite{Gondolo_1999}. Along these lines, in Sec.~\ref{sec:back}, we generalize our conclusions to intermediate mass BHs (IMBHs) and primordial BHs (PBHs).
Throughout the following analysis, we adopt a uniform background photon PSD, characterized by $f_0 = 10^8$. This choice is broadly consistent with the Galactic background reported in Ref.~\cite{Caputo_2019}, averaged over the Galactic Center region and for the range of axion masses relevant for our study. Given the exploratory nature of this work, and the simplifying assumptions already introduced to preserve analytical tractability, we do not attempt a more detailed modeling of the photon background, leaving such an investigation for future work. We emphasize, however, that the initial photon PSD enters only through the prefactor $1 + 2f_0$, while the exponential growth rate is independent of $f_0$. Consequently, results obtained for our benchmark value can be straightforwardly rescaled to other choices of the background PSD.

\subsection{Homogeneous axion distribution}\label{subsec:hom}
We first consider a homogeneous and isotropic axion distribution, for which the number
density is $n_a(\lambda)=n_a^0$. Assuming also a constant velocity dispersion $v_0$, substituting Eq.~\eqref{eq:kfinm} into Eq.~\eqref{eq:fgbar} yields
\begin{equation}
    \tilde f_\gamma( \vec{p}_1, \bar x, \bar t) =(1 + 2f_0)\left[\exp{\left({\frac{\sqrt{2\pi}}{8\,v_0} g_{a\gamma\gamma}^2 n_a^0 \bar\lambda}\right)} - 1\right],
    \label{eq:fgbarhom}
\end{equation}
where $\bar \lambda = \bar t- t_i $, with $t_i $ defined in Eq.~\eqref{eq:trajcomp}. Here and in the following, we evaluate the kernel at the center of the resonance, namely $E_1 = m_a/2$.
Equation~\eqref{eq:fgbarhom} shows that the growth is governed by the characteristic timescale
\begin{equation}
    \tau_g = \left(\frac{\sqrt{2\pi}}{8\,v_0} g_{a\gamma\gamma}^2 n_a^0\right)^{-1} = 6.6\cdot 10^{19}~\text{s}\left(\frac{10^{-10}~\text{GeV}^{-1}}{g_{a\gamma\gamma}}\right)^2\left(\frac{0.4~\text{GeV}/\text{cm}^3}{\rho_a}\right)\left(\frac{m_a}{10^{-6}~\text{eV}}\right)
    \label{eq:tg}
\end{equation}
for $v_0 \sim 10^{-3}$, which, in turn, defines the characteristic growth length scale
\begin{equation}
    L_g = c\tau_g = 6.4\cdot 10^{8}~\text{kpc}\left(\frac{10^{-10}~\text{GeV}^{-1}}{g_{a\gamma\gamma}}\right)^2\left(\frac{0.4~\text{GeV}/\text{cm}^3}{\rho_a}\right)\left(\frac{m_a}{10^{-6}~\text{eV}}\right).
    \label{eq:lg}
\end{equation}
The characteristic length in Eq.~\eqref{eq:lg} is enormous compared with typical galactic scales, which are of order $10$-$100~\text{kpc}$. Moreover, over cosmological distances, the expansion of the Universe and the associated redshift of photons must be taken into account
\cite{Abbott:1982af,Preskill:1982cy} (see also Ref.~\cite{Alvarez:2020} for a recent review). It is therefore clear that, for exponential amplification to become astrophysically relevant, the growth length must be substantially smaller than the benchmark value in Eq.~\eqref{eq:lg}. This can be achieved in three ways:
\begin{itemize}
    \item \textit{Lower axion masses}. Decreasing $m_a$ reduces the growth length. However, the minimum mass is constrained by the plasma properties of the environment. In particular, the decay into two propagating photons is kinematically forbidden for $m_a<2\,\omega_{\rm pl}$, where $\omega_{\rm pl}$ is the local plasma frequency. For reference, typical plasma frequencies in the Galactic interstellar medium can be of order $\omega_{\rm pl}\sim10^{-12}\,\mathrm{eV}$~\cite{Payez_2015, Yao:2017kcp, Galanti_2019}, while substantially higher values, potentially reaching $\omega_{\rm pl}\sim(10^{-8}\div10^{-7})\,\mathrm{eV}$, may occur in dense regions near the Galactic Center~\cite{Dodds_Eden_2010, Ponti:2017, Zajacek:2018, GRAVITY:2021hxs, EventHorizonTelescope:2022urf}.
    Observational considerations impose additional limitations. For instance, ground-based radio observations become increasingly challenging at frequencies below $\sim 20~\text{MHz}$~\cite{deGasperin:2023}, which correspond to $m_a \sim 1.6\cdot 10^{-7}~\text{eV}$. Future lunar radio observatories could potentially access lower frequencies~\cite{JESTER20091}. 
    The relevant lowest axion mass is therefore determined by both the environment and the observational capabilities under consideration;  
    \item \textit{Larger axion-photon couplings}. Increasing $g_{a\gamma\gamma}$ reduces the growth length quadratically. However, couplings significantly above the benchmark value in Eq.~\eqref{eq:lg} are already constrained over much of the axion mass range of interest; see e.g. the GitHub repository~\cite{AxionLimits};
    \item \textit{Higher DM densities}. Increasing the axion density provides a particularly effective way to reduce the growth length. Localized DM structures, whose densities may exceed the reference Galactic value by many orders of magnitude, can therefore offer significantly more favorable conditions for exponential photon amplification.    
\end{itemize}
Motivated by these considerations, we now turn to DM density profiles with enhanced central densities, investigating whether such environments can support appreciable photon amplification over astrophysically relevant length scales.

\subsection{Dark matter spike} \label{subsec:spike}

As a first example of a concentrated DM distribution, we consider the NFW profile, motivated by collisionless cold-DM simulations~\cite{Navarro_1996, Navarro_1997}: 
\begin{equation}
    \rho_\text{NFW} (r) = \frac{\rho_s}{(r/r_s)\left( 1+ r/r_s\right)^2},
    \label{eq:nfw}
\end{equation}
where $r_s $ and $\rho_s$ denote the characteristic scale radius and density, respectively. 
In the inner region, $r\ll r_s$, the NFW profile scales as $\rho_\text{NFW}\propto r^{-1}$. For the Milky Way, making the crude estimate $\rho_\text{NFW} (r) \sim \rho_\text{DM} \, R_\odot/r$, where $R_\odot \sim 8.2~\text{kpc}$, and substituting it into Eq.~\eqref{eq:lg}, yields
\begin{equation}
    L_g = 7.8 \cdot 10^7 ~ r~ \left(\frac{10^{-10}~\text{GeV}^{-1}}{g_{a\gamma\gamma}}\right)^2\left(\frac{m_a}{10^{-6}~\text{eV}}\right).
    \label{eq:estnfw}
\end{equation}
For our reference parameters, $L_g$ exceeds the corresponding Galactocentric distance $r$ by several orders of magnitude, suggesting that an ordinary NFW cusp is insufficient to produce appreciable exponential amplification over astrophysically relevant distances.~\footnote{This estimate assumes locally constant density and velocity dispersion, whereas both quantities vary along photon trajectories in a NFW halo. Equation~\eqref{eq:estnfw} should therefore be regarded as a back-of-the-envelope conclusion. Nevertheless, it illustrates why the relatively shallow NFW cusp is unfavorable for the mechanism considered here. }

A significantly different situation may arise in the presence of a SMBH. Indeed, the growth of a central SMBH can substantially reshape the surrounding DM distribution, potentially leading to the formation of a much steeper \textit{spike}~\cite{Gondolo_1999, Ullio_2001, Sadeghian:2013laa, Ferrer_2017, Bertone:2024, Bertone_2025}. To describe this possibility, we start from a generalized NFW (gNFW) profile,
\begin{equation}
    \rho_\text{gNFW}(r) = \frac{\rho_s}{\left(r/r_s\right)^\gamma \left(1 + r/r_s\right)^{3-\gamma}},
    \label{eq:gnfw}
\end{equation}
which reduces to the standard NFW profile for $\gamma = 1$. Following Ref.~\cite{Gondolo_1999}, we parametrize the resulting spike profile as:
\begin{equation}
    \rho_\text{sp}(r) = \begin{cases}
        0\qquad \qquad\qquad \qquad \,\,\,\,\,r\leq \tilde R\\
        \rho_\text{sp0}\,\left(r/R_\text{sp}\right)^{-\gamma_\text{sp}}\qquad \tilde R < r \leq R_\text{sp}\\
        \rho_\text{gNFW}(r)\qquad\qquad \quad \,\,r>R_\text{sp}
    \end{cases},
    \label{eq:rhosp}
\end{equation}
where  $R_\text{sp}$ is the spike radius, $\gamma_\text{sp}$ its inner slope, and $\rho_\text{sp0} \equiv \rho_{\rm gNFW}(R_{\rm sp}) $ ensures continuity. We take $\tilde R = 2\,r_\text{BH}$, with $r_\text{BH} = 2GM_\text{BH}/c^2$ the Schwarzschild radius of a mass-$M_\text{BH}$ BH. This choice is motivated by the relativistic treatment of Ref.~\cite{Sadeghian:2013laa}, which finds that the DM density vanishes at $\tilde R = 2\,r_\text{BH}$, rather than at $r = 4\,r_\text{BH}$, as in the original Newtonian prescription of Ref.~\cite{Gondolo_1999}. However, we remark that the piecewise profile in Eq.~\eqref{eq:rhosp} should not be identified with the exact relativistic result, for which the density decreases smoothly to zero near the inner boundary, rather than following an unmodified power law down to $\tilde R$.
For a SMBH growing adiabatically at the center of a collisionless cusp, the spike parameters are related to those of the initial gNFW halo through~\cite{Gondolo_1999}:
\begin{equation}
    \gamma_\text{sp} = \frac{9-2\gamma}{4-\gamma}, \qquad \qquad R_\text{sp} = a_\gamma r_s \left(\frac{M_\text{BH}}{\rho_s r_s^3}\right)^{1/(3-\gamma)},
    \label{eq:gsp}
\end{equation}
where $a_\gamma$ is obtained by interpolating the tabulated values reported in  Ref.~\cite{Gondolo_1999}. For more general formation histories, these relations need not hold, and the spike radius and slope can instead be treated as independent phenomenological parameters. In this work, we focus on the adiabatic scenario described by Eq.~\eqref{eq:gsp}.
For concreteness, we consider Sgr~A$^*$, the SMBH at the center of the Milky Way, with mass $M_{\rm BH}\sim 4.3\cdot10^6~\text{M}_\odot$. Measurements of the orbits of the S-stars provide constraints on the allowed spike parameters~\cite{Lacroix:2018zmg, Shen:2023kkm}. As a representative benchmark, we adopt 
\begin{equation}
    \gamma = 0.8 \longrightarrow \gamma_\text{sp} = \frac{37}{16}\sim 2.31, \; R_\text{sp} = 25.2~\text{pc},
    \label{eq:combi}
\end{equation}
which describes a spike with a density near the maximum allowed by the current observational bounds, as discussed in Ref.~\cite{Shen:2023kkm}.  Other viable benchmark points can be found in Table~B1 of Ref.~\cite{Shen:2023kkm}. The determination of $r_s$ and $\rho_s$, and consequently of the spike radius and
normalization, is discussed in Appendix~\ref{app:cuspy}.
Notice that Ref. \cite{Shen:2023kkm} does not consider non-adiabatic profiles and finds that no profiles substantially increase the peak density. However, that work only partially relaxes the non-adiabatic assumption, in that $\gamma_{\rm sp}$ and $R_{\rm sp}$ are only allowed to deviate from Eq. \eqref{eq:gsp} one at a time. We leave fully non-adiabatic spikes, in which both $\gamma_{\rm sp}$ and $R_{\rm sp}$ are free parameters, to future work.

\begin{figure}
  \centering
  \includegraphics[width=0.55\textwidth]{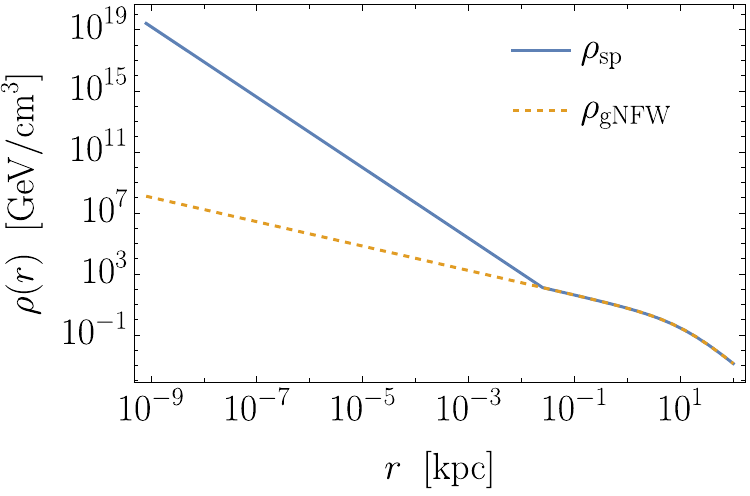}
  \caption{
    Comparison between the DM spike profile $\rho_{\rm sp}$ (solid line), defined in Eq.~\eqref{eq:rhosp}, and the underlying gNFW profile $\rho_{\rm gNFW}$ (dashed line), given in Eq.~\eqref{eq:gnfw}. The spike parameters are those of Eq.~\eqref{eq:combi}, while the corresponding gNFW scale radius and density are specified in Appendix~\ref{app:cuspy}.
  }
  \label{fig:density_profiles}
\end{figure}

Fig.~\ref{fig:density_profiles} compares the resulting spike with the underlying gNFW profile. The presence
of the SMBH enhances the DM density by several orders of magnitude in the innermost region, potentially providing conditions favorable for stimulated axion decay.
We now evaluate the photon amplification associated with this density profile. To this end, we adopt the MB ansatz of Eq.~\eqref{eq:favir}, allowing the velocity dispersion $v_0$ to depend on radius. Strictly speaking, this ansatz does not represent the equilibrium PSD of a collisionless DM spike. Nevertheless, as shown in Appendix~\ref{app:isotr}, replacing it with an isotropic stationary distribution consistent with Eq.~\eqref{eq:rhosp} modifies the kernel only by an $\mathcal O(1)$ factor. This motivates our use of the simpler MB description. Deep inside the spike, the gravitational potential is dominated by the SMBH. Assuming an isotropic velocity distribution, the Jeans equation gives:
\begin{equation}\label{eq:vdisp}
    v_0^2(r) \sim \frac{1}{4(\gamma_\text{sp} + 1)}\left(\frac{r}{\tilde R}\right)^{-1}.
\end{equation}
A derivation is provided in Appendix~\ref{app:cuspy}.
Combining the spike density in Eq.~\eqref{eq:rhosp}, the velocity dispersion in Eq.~\eqref{eq:vdisp}, and the kernel in Eq.~\eqref{eq:kfinm}, we find, at the center of the resonance,
\begin{equation}
    K(\vec{p}_1, \lambda) = C \,\rho_\text{eff}(r(\lambda)) \qquad  
    \rho_\text{eff}(r)  = \rho_\text{BH}\left(\frac{r(\lambda)}{\tilde R}\right)^{-\gamma_\text{sp} + \frac{1}{2}},
    \label{eq:tilderhosp}
\end{equation}
where we have introduced 
\begin{equation}
    C \equiv  \sqrt\frac{\pi(\gamma_\text{sp} + 1)}{8}\frac{g_{a\gamma\gamma}^2}{m_a} \qquad   \rho_\text{BH} \equiv \rho_\text{sp}(\tilde R) =\rho_\text{sp0}\left(\frac{\tilde R}{R_\text{sp}}\right)^{-\gamma_\text{sp}},
    \label{eq:rhospren}
\end{equation}
The quantity $\rho_\text{BH}$ denotes the DM density extrapolated at $r = \tilde R$ following Eq.~\eqref{eq:rhosp}. For our benchmark parameters, we find $\rho_\text{BH} = 2.6 \cdot 10^{19}~\text{GeV}/\text{cm}^3$.  Strictly speaking, the previous computation should distinguish between the spike region $r\leq R_\text{sp}$ and the outer halo $r> R_\text{sp}$, where the density follows the gNFW profile. However, as we show below, the contribution to the gain is strongly concentrated toward the innermost part of the spike. This allows us to neglect the outer halo contribution in our analytical estimate. We now integrate Eq.~\eqref{eq:fgbar} along a radially outgoing photon trajectory, parametrized as
\begin{equation}
\begin{split}
    &r(\lambda) = \bar r - c\left[ (\bar t - t_i) - \lambda\right], \\
    &t(\lambda) = t_i + \lambda,
\end{split}\label{eq:trajcomp2} \qquad t_i = \max\left\{0, \bar t - \frac{\bar r - \tilde R}{c}\right\}.
\end{equation}
The trajectory begins at $r_i\equiv\bar r-c(\bar t-t_i)$
and reaches the observation point $(\bar r,\bar t)$. Then, we find
\begin{equation}
    \tilde f_\gamma(\vec{p}_1, \bar r, \bar t) = (1 + 2f_0)\left\{\exp\left[\frac{C}{\gamma_\text{sp}-\frac{3}{2}}\left(\frac{r_i}{c}\rho_\text{eff}(r_i) - \frac{\bar r}{c}\rho_\text{eff}(\bar r)\right)\right]-1\right\},
    \label{eq:spikef}
\end{equation}
Analogously, for a photon propagating radially from $\tilde R$ outwards,
\begin{equation}
    \tilde f_\gamma(\vec{p}_1, r(\lambda), t(\lambda)) = (1 + 2f_0)\left\{\exp\left[\frac{C}{\gamma_\text{sp}-\frac{3}{2}}\left(\frac{\tilde R}{c}\rho_\text{eff}(\tilde R) - \frac{r(\lambda)}{c}\rho_\text{eff}(r(\lambda) )\right)\right]-1\right\}.
    \label{eq:spikefout}
\end{equation}
Defining the exponential gain $G(r)$ through $\tilde f_\gamma=(1+2f_0)(e^{G(r)}-1)$, we find~\footnote{For a NFW halo, the exponent would read
\begin{equation}
    G^\text{NFW}(r) \sim \sqrt{\pi}\frac{g_{a\gamma\gamma}^2}{m_a} \rho_\text{sp0} R_\text{sp}\left(\frac{r}{\tilde R}\right)^{1/2} \sim 7.2\cdot 10^{-6}\,\left(\frac{g_{a\gamma\gamma}}{10^{-10}~\text{GeV}^{-1}}\right)^2\left(\frac{10^{-6}~\text{eV}}{m_a}\right)\left(\frac{r}{R_\odot}\right)^{1/2},
\end{equation}
confirming indeed that it is negligible within the parameter space analyzed in this work. We have normalized the radius to $R_\odot$, the Earth Galactocentric distance.
}
\begin{equation}\label{eq:gainfac}
    G(r)= G_\text{max}
    \left[ 1-\left(\frac{r}{\tilde R}\right)^{-\gamma_\text{sp} + 3/2}
    \right].
\end{equation}
For $\gamma_{\rm sp}>3/2$, the contribution from large radii decreases, and the gain approaches the limiting value
\begin{equation}
    G_{\rm max} \equiv \frac{C}{\gamma_{\rm sp}-3/2} \frac{\tilde R}{c}\rho_{\rm BH}\sim0.4  \left(\frac{g_{a\gamma\gamma}} {10^{-10}\,\mathrm{GeV}^{-1}}\right)^2 \left( \frac{10^{-6}\,\mathrm{eV}}{m_a}
    \right),
\label{eq:gain}
\end{equation}
for our benchmark spike. For the slope in Eq.~\eqref{eq:combi}, the exponent in Eq.~\eqref{eq:gainfac} becomes $3/2 - \gamma_\text{sp} = -13/16$. Therefore, the gain is dominated by the innermost region of the spike, with increasingly small contributions from larger radii.
As $R_{\rm sp}\gg\tilde R$,  the integrated gain is already very close to its limiting value well before reaching the outer spike radius. This justifies neglecting the outer halo contribution when estimating the amplification. 
The dominance of the innermost region also highlights an important limitation of our analytical estimate. The spike
profile in Eq.~\eqref{eq:rhosp} is an idealized approximation near the inner cutoff, where relativistic corrections to the DM distribution become relevant~\cite{Sadeghian:2013laa, Caiozzo:2025mye}.
Consequently, Eq.~\eqref{eq:gain} should be interpreted as a benchmark estimate within our simplified model, rather than a precise prediction for the Galactic Center.

As expected, Eq.~\eqref{eq:gain} shows that the gain scales as $G_{\rm max}\propto g_{a\gamma\gamma}^2/m_a$. The quadratic dependence on the axion-photon coupling follows directly from the decay matrix element, while the inverse dependence on the axion mass reflects the larger number density of lighter axions at fixed DM energy density.
However, the amplification is also sensitive to the plasma environment, which can modify photon propagation and suppress axion decay below the relevant kinematic threshold. These effects may be particularly important in the immediate vicinity of Sgr~A$^*$. Observationally motivated accretion-flow models suggest electron densities of order $n_e\sim(10^6\div10^7)\,\mathrm{cm}^{-3}$ near the SMBH, corresponding, in the cold-plasma approximation, to plasma frequencies $\omega_{\rm pl}\sim(10^{-8} \div 10^{-7}) ~\mathrm{eV}$~\cite{Dodds_Eden_2010, Ponti:2017, Zajacek:2018, GRAVITY:2021hxs, EventHorizonTelescope:2022urf}. However, the precise value remains uncertain, as it depends on the spatial distribution and thermodynamic properties of the accreting plasma. In particular, the high electron temperatures and strong magnetic fields expected near Sgr~A$^*$ can modify the photon dispersion relation relative to the cold-plasma approximation. A quantitative assessment of these effects is beyond the scope of the present work. Within the benchmark assumptions, Eq.~\eqref{eq:gain} therefore suggests that obtaining a large exponential gain around Sgr~A$^*$ would require axion-photon couplings close to, or potentially exceeding, existing experimental bounds over the mass range of interest. In Sec.~\ref{sec:back}, we examine this conclusion numerically and extend our analysis to DM spikes around IMBHs and PBHs, which may provide more favorable conditions for amplification.

We conclude this section by emphasizing the considerable astrophysical uncertainties associated with DM spikes in the Galactic Center. The GS construction assumes adiabatic growth of a central SMBH within an initially cuspy, collisionless DM halo. More realistic formation histories, including non-adiabatic BH growth, off-center seeds, mergers, and gravitational heating by stars, can substantially modify or even disrupt the resulting spike~\cite{Ullio_2001, Bertone:2024, Bertone_2025, Caiozzo:2025mye,  Herrera:2026, Sharpe:2026}.
Measurements of stellar orbits provide valuable constraints on the parameters of a given spike model~\cite{Lacroix:2018zmg, Shen:2023kkm}. However, these constraints do not establish that such a spike must exist, nor do they uniquely determine the density distribution at radii much smaller than those directly probed by stellar dynamics. Furthermore, even if a steep power-law spike forms, its extrapolation down to the inner cutoff is not physically accurate, since relativistic capture causes the density to decrease toward zero~\cite{Sadeghian:2013laa}.
Our results should therefore be regarded as an illustrative benchmark for an idealized adiabatic spike, rather than a model-independent prediction for stimulated axion decay in the Galactic Center. Nevertheless, the formalism developed here provides a useful starting point for more refined investigations incorporating realistic DM distributions, gravitational effects, and the surrounding plasma environment.

\section{Gravitational detuning of photon amplification}\label{sec:detuning}
The estimates presented in the previous sections were obtained assuming flat spacetime. In realistic galactic environments, however, this approximation may break due to the gravitational potentials associated with DM substructures and, most importantly for our purposes, the central SMBH. In particular, as photons propagate away from the SMBH, they undergo gravitational redshift and may eventually move outside the resonance band required for stimulated axion decay, potentially suppressing the exponential enhancement~\cite{Arza_2020}.

However, gravitational redshift does not necessarily prevent a photon from stimulating further decays, since it may remain resonant with axions of different momenta. The relevant question is therefore whether photons are redshifted outside the resonance bandwidth set by the axion momentum dispersion before significant exponential enhancement can develop. In other words, we need to compare the characteristic gravitational detuning length with the exponential growth length derived in the previous section. In the following, we adopt the benchmark spike model introduced in Sec.~\ref{subsec:spike}.

A photon emitted at radius $R_{\rm em}$ with energy $E_{\rm em}$ is observed at radius $R_{\rm obs}$ with energy
\begin{equation}
    E_\text{obs} = E_\text{em} \frac{\sqrt{1 +2 \Phi(R_\text{em})}}{\sqrt{1 +2 \Phi(R_\text{obs})}},
    \label{eq:Eobs}
\end{equation}
where $\Phi$ denotes the gravitational potential, and the energies are measured by static observers at the corresponding radii. Since the enhancement is dominated by the innermost region of the spike, the gravitational potential is well approximated by the contribution of the SMBH alone, as discussed in Appendix~\ref{app:cuspy}. Introducing the dimensionless radius $s = r/\tilde R$, we have:
\begin{equation}
    \Phi(r) = -\frac{G M_\text{BH}}{r} =  -\frac{1}{4}\left(\frac{r}{\tilde R}\right)^{-1} = -\frac{1}{4\,s}.
    \label{eq:adimr}
\end{equation}
Equation~\eqref{eq:Eobs} then becomes
\begin{equation}
    E_\text{obs} = E_\text{em} \frac{\sqrt{1 -\frac{1}{2\,s_\text{em}}}}{\sqrt{1 -\frac{1}{2\,s_\text{obs}}}}.
\end{equation}
Assuming that photons are initially produced near the center of the resonance, $E_{\rm em}\sim m_a/2$, they can continue to stimulate axion decays as long as their gravitational energy shift remains comparable to or smaller than the axion momentum dispersion. In formulae:
\begin{equation}
    \Delta E \sim \frac{m_a}{2}\left(1 - \frac{\sqrt{1 -\frac{1}{2\,s_\text{em}}}}{\sqrt{1 -\frac{1}{2\,s_\text{obs}}}}\right) \lesssim m_a\, v_0(s_\text{obs}).
    \label{eq:cond}
\end{equation}
Once the gravitational redshift exceeds this characteristic energy scale, the photon becomes significantly detuned and its contribution to stimulated decay is strongly suppressed. For a fixed emission radius $s_{\rm em}$, saturating Eq.~\eqref{eq:cond} therefore provides an estimate of the radius $s_{\rm obs}$ at which the photon effectively leaves the resonance band.

\begin{figure}[t]
    \centering

    \begin{subfigure}[b]{0.48\textwidth}
        \centering
        \includegraphics[width=\linewidth]{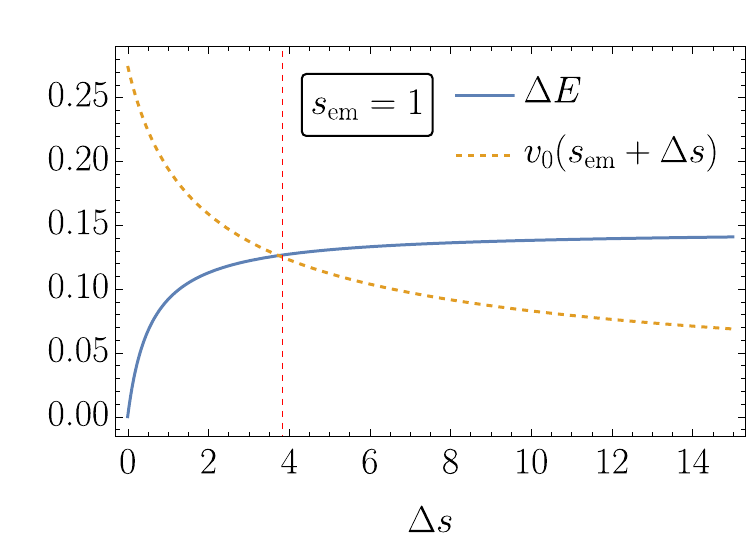}
        \caption*{}
    \end{subfigure}
    \hfill
    \begin{subfigure}[b]{0.48\textwidth}
        \centering
        \includegraphics[width=\linewidth]{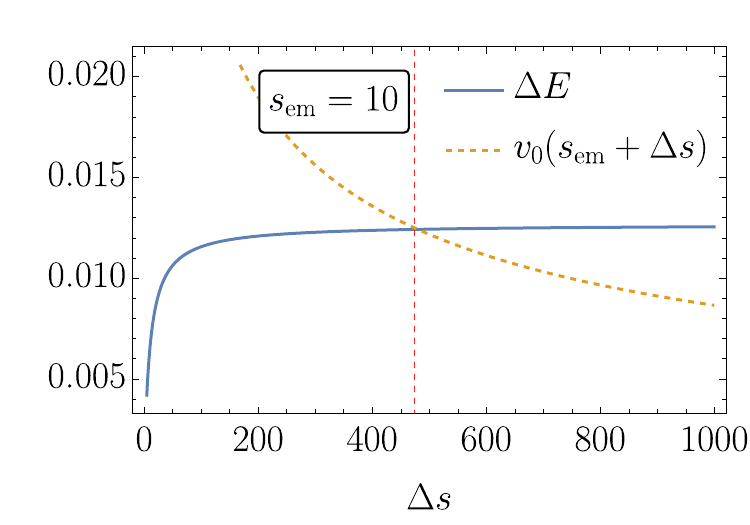}
        \caption*{}
    \end{subfigure}

    \caption{Comparison between the left- and right-hand sides of Eq.~\eqref{eq:cond}, after removing the common dependence on $m_a$. The left and right panels corresponds to $s_\text{em} = 1$ and $s_\text{em} =10$, respectively, with $\Delta s = s_\text{obs}-s_\text{em}$. The vertical red dashed line indicates the analytical estimate of the crossing point given in Eq.~\eqref{eq:lead}.}
    \label{fig:res}
\end{figure}

\begin{figure}
  \centering
  \includegraphics[width=0.55\textwidth]{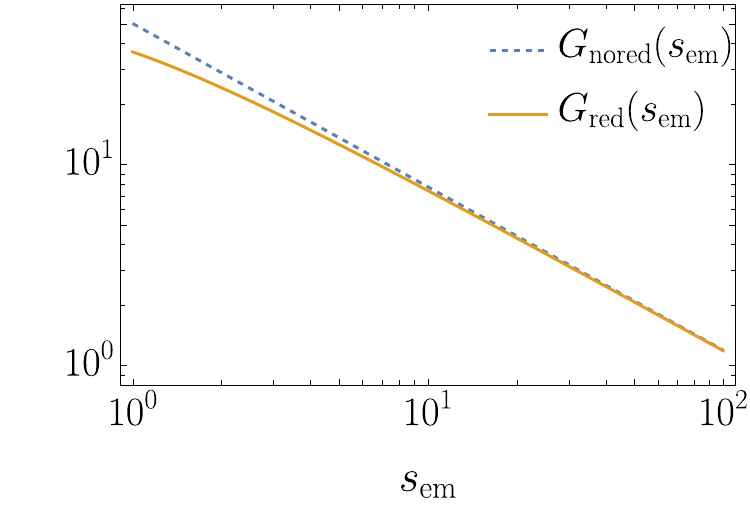}
  \caption{Comparison between the gain factors including (solid curve) and neglecting (dashed curve) gravitational detuning, for photons emitted at different values of $s_\text{em}$, as defined in Eq.~\eqref{eq:Gcomp}. Within our approximate criterion, gravitational detuning reduces the gain by roughly $25\%$ near $s_\text{em} \sim 1$, while its effect becomes progressively less important at larger radii. We adopt $m_a = 10^{-8}~\text{eV}$, $g_{a\gamma\gamma} = 10^{-10}~\text{GeV}^{-1}$ for the present plot, although the relative suppression is independent of these parameters.
  }
  \label{fig:compG}
\end{figure}

Fig.~\ref{fig:res} compares the two sides of Eq.~\eqref{eq:cond} for $s_\text{em} = 1, 10$ as functions of $\Delta s \equiv s_\text{obs}-s_\text{em}$. The intersection of the two curves identifies the characteristic radius at which the resonance condition is no longer efficiently satisfied. This radius can also be estimated analytically. Substituting the velocity dispersion in Eq.~\eqref{eq:vdisp} into Eq.~\eqref{eq:cond}, and saturating the inequality, we obtain
\begin{equation}
    \left(1 - \frac{1}{2s_\text{obs}}\right)\left(1 -  \sqrt{\frac{1}{ (\gamma_\text{sp} +1)s_\text{obs}}} \right)^2 \approx 1 - \frac{1}{2s_\text{em}},
\end{equation}
which, expanded to leading order in $1/s_\mathrm{obs}$, yields
\begin{equation}
    s_\text{obs} \approx \frac{16}{\gamma_\text{sp} + 1} s_\text{em}^2.
    \label{eq:lead}
\end{equation}
As illustrated in Fig.~\ref{fig:res}, this approximation provides a useful estimate of the numerical solution of Eq.~\eqref{eq:cond}, and we will adopt it in the following analytical discussion.
To quantify the impact of gravitational detuning on the photon amplification, we compare the gain factor defined after Eq.~\eqref{eq:spikefout} with and without accounting for gravitational redshift, generalizing it to trajectories starting from arbitrary $s_{\rm em}$.
We estimate the effect of detuning by assuming that amplification proceeds at the unmodified rate until the photon reaches $s_{\rm obs}$, beyond which its contribution is neglected. The corresponding gain factors are
\begin{equation}
    G_\text{nored}(s_\text{em}) = G_\text{max} ~s_\text{em}^{-\gamma_\text{sp} + \frac{3}{2}} \qquad G_\text{red}(s_\text{em}) = G_\text{max} ~\left(s_\text{em}^{-\gamma_\text{sp} + \frac{3}{2}} - ~s_\text{obs}^{-\gamma_\text{sp} + \frac{3}{2}}\right),
    \label{eq:Gcomp}
\end{equation}
where $s_\text{obs}$ can be estimated using Eq.~\eqref{eq:lead}, and we have used the definition of $G_\text{max}$ in Eq.~\eqref{eq:gain}. 
The two gain factors are compared in Fig.~\ref{fig:compG}. Within this approximation, gravitational detuning reduced the maximal gain by roughly $25\%$ for photons emitted near $s_\mathrm{em}\sim1$, while its relative effect rapidly decreases at larger emission radii.

This behavior can be understood from the relatively large velocity dispersion predicted within the spike, as shown in Eq.~\eqref{eq:vdisp}. Because of that, photons remain resonant with axions of different momenta over a substantial propagation distance.  Moreover, since the exponential gain is dominated by the innermost region of the spike, as shown by Eq.~\eqref{eq:gainfac}, a significant fraction of the enhancement can develop before the photons become strongly detuned.
These considerations suggest that gravitational redshift does not necessarily prevent exponential amplification in a DM spike, although it can reduce the accumulated gain. Throughout the remainder of this work, we therefore neglect gravitational detuning for simplicity, bearing in mind that this approximation may overestimate the growth exponent.~\footnote{As the process is exponential in nature, a correction of order unity to the gain may substantially affect the final photon PSD. However, in the absence of a signal, the impact on the inferred bounds on $g_{a\gamma\gamma}$ is typically milder. Indeed, as discussed in Appendix~\ref{app:isotr}, a multiplicative correction $C$ to the gain changes the bounds on $g_{a\gamma\gamma}$ approximately as $g_{a\gamma\gamma}\propto C^{-1/2}$. While such corrections should be accounted for in a more precise prediction of the observable signal, they are comparable to other uncertainties already introduced by the simplifying assumptions of our analysis. We therefore neglect them in the following, as their inclusion would not significantly improve the overall accuracy of our results.}  

We stress that the present calculation provides only an approximate estimate of gravitational detuning. In particular, the precise resonance bandwidth, and therefore the radius at which photons become significantly detuned, depends on the detailed axion velocity distribution. Quantitative corrections to our estimates are therefore expected, but the qualitative conclusion remains unchanged: the finite momentum dispersion of the axion population allows gravitationally redshifted photons to continue stimulating decays, thereby mitigating the suppression of the exponential enhancement.
Finally, we comment on the non-relativistic approximation adopted throughout this work. Equation~\eqref{eq:vdisp} predicts $v_0 \sim 0.3$ at $r = \tilde R$, indicating that the axion population is only moderately non-relativistic in the innermost region of the spike. Relativistic corrections may therefore affect the quantitative predictions, particularly close to the SMBH. Nevertheless, we do not expect them to qualitatively alter the physical mechanism discussed here. A fully relativistic treatment, including the detailed PSD and photon propagation in curved spacetime, is left for future analysis.

\section{Backreaction on the axion dark matter density}\label{sec:back}
In Sec.~\ref{sec:prof}, we computed the enhancement of the PSD of photons in the presence of a DM spike. In particular, Eqs.~\eqref{eq:spikefout} and~\eqref{eq:gain} show that such enhancement can become exponentially large in certain regions of the $g_{a\gamma\gamma}-m_a$ parameter space. There, the stimulated production of photons may significantly deplete the initial axion DM density, making it necessary to account for the backreaction on the spike profile. In the following, we introduce some simplifying assumptions that allow us to gain analytical insight into this effect, before turning to a numerical investigation. For non-relativistic axions, neglecting their spatial transport, Eq.~\eqref{eq:fa} becomes
\begin{equation}
    \frac{\partial f_a(\vec{p}_a)}{\partial t} \sim  -\frac{1}{4m_a}\int d\Pi_b d\Pi_c ~(2\pi)^4 \delta^4(p_a - p_b - p_c )|\mathcal{M}_0|^2f_a(\vec{p}_a)\left(1 + f_\gamma(\vec{p}_b) +f_\gamma(\vec{p}_c) \right),
    \label{eq:fas}
\end{equation}
where we have used the approximation in Eq.~\eqref{eq:Bsimp}. Note that while non-negligible transport may indeed take place in a realistic DM halo, neglecting transport is a conservative assumption. This is true because transport would replenish the active DM population~\cite{Choi:2026lcy}, such that we are here overestimating the backreaction and underestimating the visible signal. Here, the subscripts \(b,c\) label the momenta of the two photons produced in the decay, while $\vec{p}_1$ continues to denote the radially outgoing photon direction. 
As shown in Appendix~\ref{app:back}, Eq.~\eqref{eq:fas} can be simplified to 
\begin{equation}
     \frac{\partial f_a(\vec{p}_a)}{\partial t} = -f_a(\vec{p}_a) \Gamma_a\left[\left(1 + 2f_0\right) + 2\times \frac{ \int d\Omega_b \,\tilde f_\gamma(\vec{p}_b)}{4\pi}\right]\, .
\label{eq:res}
\end{equation}
This expression shows that the local depletion of the axion population depends on the photon PSD averaged over all propagation directions.
Integrating over the axion phase space, we obtain the corresponding equation for the axion number density. Following Appendix~\ref{app:back}, the resulting system can be written as
\begin{equation}
    \begin{split}
        &\frac{\partial}{\partial t} \log n_a(r, t) \equiv - t_\text{eff}^{-1}( r, t)\\
        &  \tilde f_\gamma^\text{out/in}(\pm \vec{p}_1,  r , t) =  (1 + 2f_0)\left\{ \exp\left(\frac{\sqrt{2\pi}}{8} g_{a\gamma\gamma}^2\int_{0}^{t- t_{i}^\pm}d\nu ~\frac{n_a(r_\pm(\nu), t_\pm(\nu))}{v_0(r_\pm(\nu), t_\pm(\nu))} \right) -1\right\}.
    \end{split}
    \label{eq:systtext}
\end{equation}
Here, $r_\pm(\nu)$ and $t_\pm(\nu)$ denote the outgoing and ingoing photon trajectories, respectively, ending at the spacetime point $(r,t)$, while $t_i^\pm$ are their corresponding initial time. The outgoing trajectory is given by Eq.~\eqref{eq:trajcomp2}, which can be straightforwardly modified to describe the ingoing case. Notice that, while the axion density evolves locally, the photon PSD depends on the evolving axion density integrated along the corresponding trajectory.
The \textit{local effective depletion timescale} $t_\text{eff}$ follows from Eqs.~\eqref{eq:appdfa} and~\eqref{eq:domapp}, and reads
\begin{equation}\label{eq:teff}
    t_\text{eff}^{-1}( r, t) \equiv  \Gamma_a\left\{\left(1 + 2f_0\right) + \frac{1}{2\pi}\left(\tilde f_\gamma^\text{out}(\vec{p}_1, r,   t) \left(\frac{\tilde R}{ r}\right)^2 + \tilde f_\gamma^\text{in}(-\vec{p}_1, r,  t) \left[4\pi -\left(\frac{\tilde R}{r}\right)^2\right]\right)\right\} .
\end{equation}
The system~\eqref{eq:systtext}, together with Eq.~\eqref{eq:teff}, defines an integro-differential equation for the axion density, whose initial condition is given by the DM spike profile in Eq.~\eqref{eq:rhosp}. In particular, the local depletion rate depends on the photon PSD, which in turn depends on the evolving axion density along the photon trajectories.

If we are interested in measurements at the present time, which we take to be $t_\odot\sim H_0^{-1}$ for our estimates, backreaction can be neglected provided that $t_{\rm eff}(r,t)\gg H_0^{-1}$ throughout the relevant evolution. In this regime, the results obtained in Sec.~\ref{subsec:spike} without accounting for backreaction remain applicable.
Conversely, when $t_{\rm eff}(r,t)\lesssim H_0^{-1}$ over a sufficiently long period, the axion population may undergo substantial depletion, and its evolution must be determined from the coupled system in Eq.~\eqref{eq:systtext}. 
Finally, because $t_\text{eff}^{-1}( r, t)$ is only relevant when the $\tilde f_\gamma$ terms dominate, we can nelect the first term in Eq.~\eqref{eq:teff}.
In order to determine the axion number density and the photon PSD reaching Earth today, we solve the coupled system in Eq.~\eqref{eq:systtext} numerically, using an adaptive timestep algorithm that allows us to resolve the rapid evolution associated with the local depletion timescale $\sim t_\text{eff}(r, t)$, while following the system up to cosmological times.~\footnote{The adaptive implementation, generated with assistance from ChatGPT, can be found here~\cite{AdaptiveSpike}.} 

\begin{figure}
  \centering
  \includegraphics[width=0.8\textwidth]{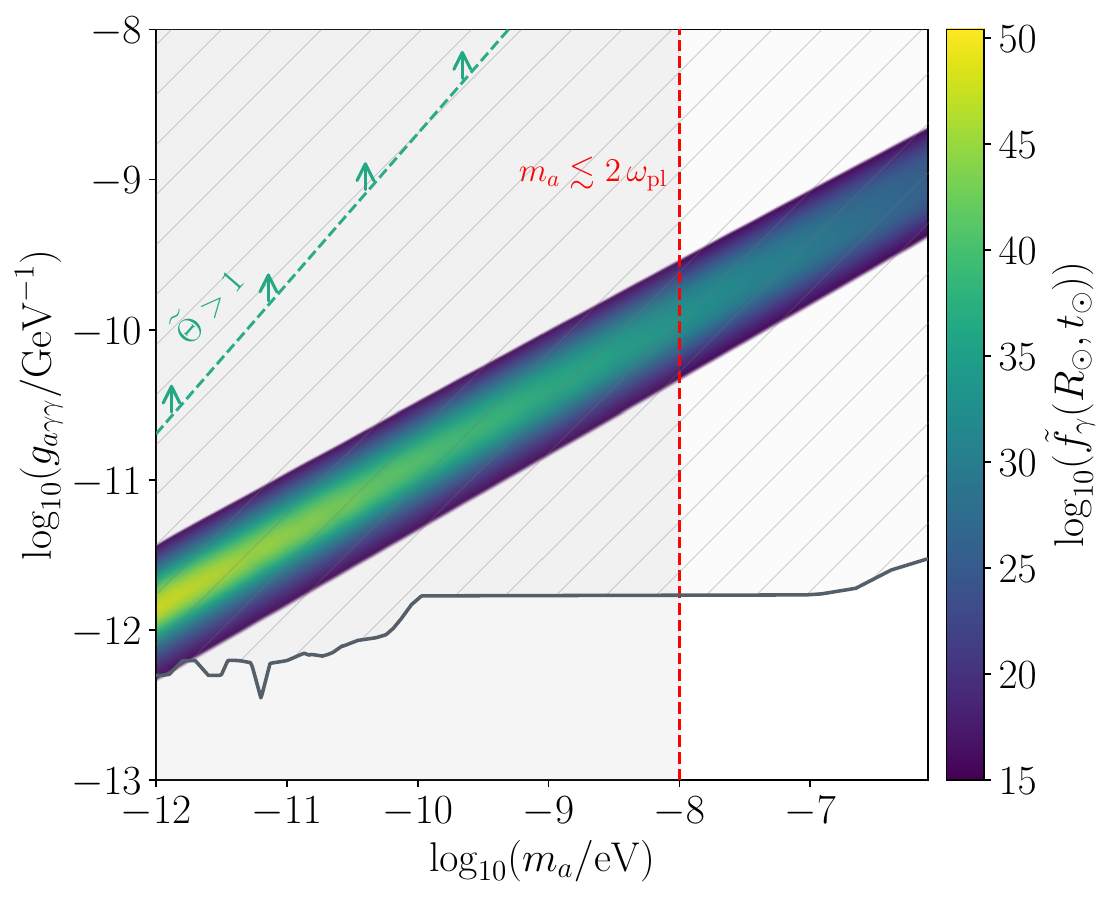}
  \caption{Photon PSD reaching Earth today as a function of the axion mass $m_a$ and coupling $g_{a\gamma\gamma}$, for the benchmark Sgr~A$^*$ DM spike introduced in Sec.~\ref{subsec:spike}. The resulting band reflects the competition between stimulated photon amplification and the depletion of the axion population. The curve $\tilde\Theta=1$ indicates the approximate transition between the Boltzmann/incoherent and coherent regimes. The hatched region indicates parameter space excluded by existing constraints, whose combined exclusion envelope is taken from the AxionLimits repository~\cite{AxionLimits}. Finally, the red vertical line represents an indicative value for the plasma frequency around Sgr~A$^*$.}
  \label{fig:bands}
\end{figure}

We first consider  $\text{Sgr A}^*$ and the benchmark spike parameters introduced in Sec.~\ref{subsec:spike}, showing the results in Fig.~\ref{fig:bands}. In particular, we focus on \textit{grazing} photon trajectories, namely trajectories that, as seen from Earth, pass close to the inner spike boundary $\tilde R$ and continue on the opposite side of the SMBH. This choice avoids imposing a boundary condition at the SMBH surface while retaining the photon trajectories that sample the densest regions of the spike and may therefore experience substantial amplification. 
Figure~\ref{fig:bands} identifies a relatively narrow band in the $g_{a\gamma\gamma}-m_a$ plane where an appreciable photon PSD can reach Earth today. The band approximately follows the scaling $g_{a\gamma\gamma}\propto m_a^{1/2}$, as expected from the structure of the gain in Eqs.~\eqref{eq:kfinm} and~\eqref{eq:rhospren}, which depends on the combination $g_{a\gamma\gamma}^2/m_a$. Below this band, the amplification rate is too small for significant exponential growth to develop over the available timescale. Above the band, instead, the stimulated decay becomes sufficiently efficient to deplete the initial spike on timescales much shorter than $t_\odot$. Consequently, within our assumed initial conditions and subsequent evolution, the residual axion density at the present time is too small to sustain substantial photon amplification. The observable enhancement is therefore largest in the intermediate region, where the growth rate is sufficiently large to produce a signal, but the backreaction has not yet significantly depleted the axion population. For visualization purposes, we restrict the displayed photon PSD to $\log_{10}\tilde f_\gamma\geq15$, well below the values relevant for observational detectability, as discussed in Sec.~\ref{sec:detect}.

\begin{figure}[htbp]
  \centering
  \begin{subfigure}[b]{0.62\textwidth}
    \centering
    \includegraphics[width=\textwidth]{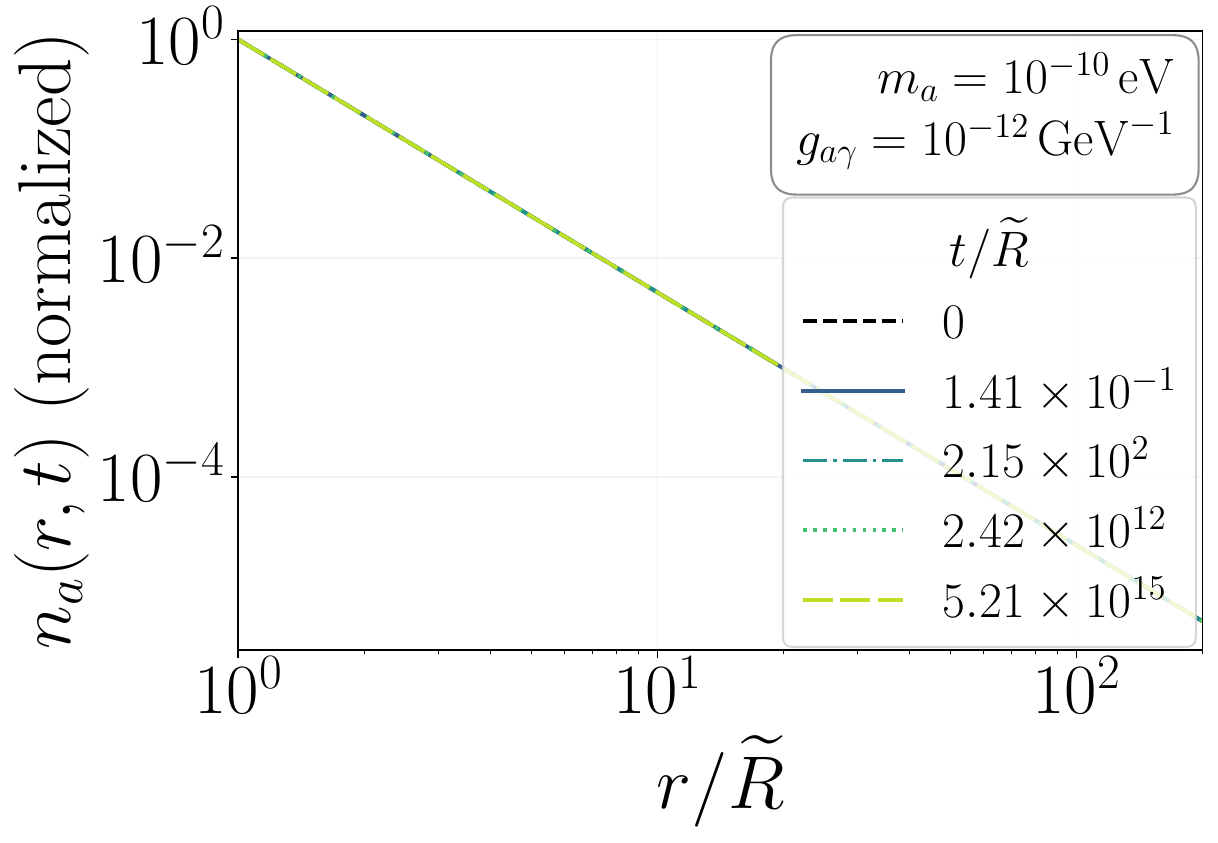}
  \end{subfigure}
  \hfill
  \begin{subfigure}[b]{0.62\textwidth}
    \centering
    \includegraphics[width=\textwidth]{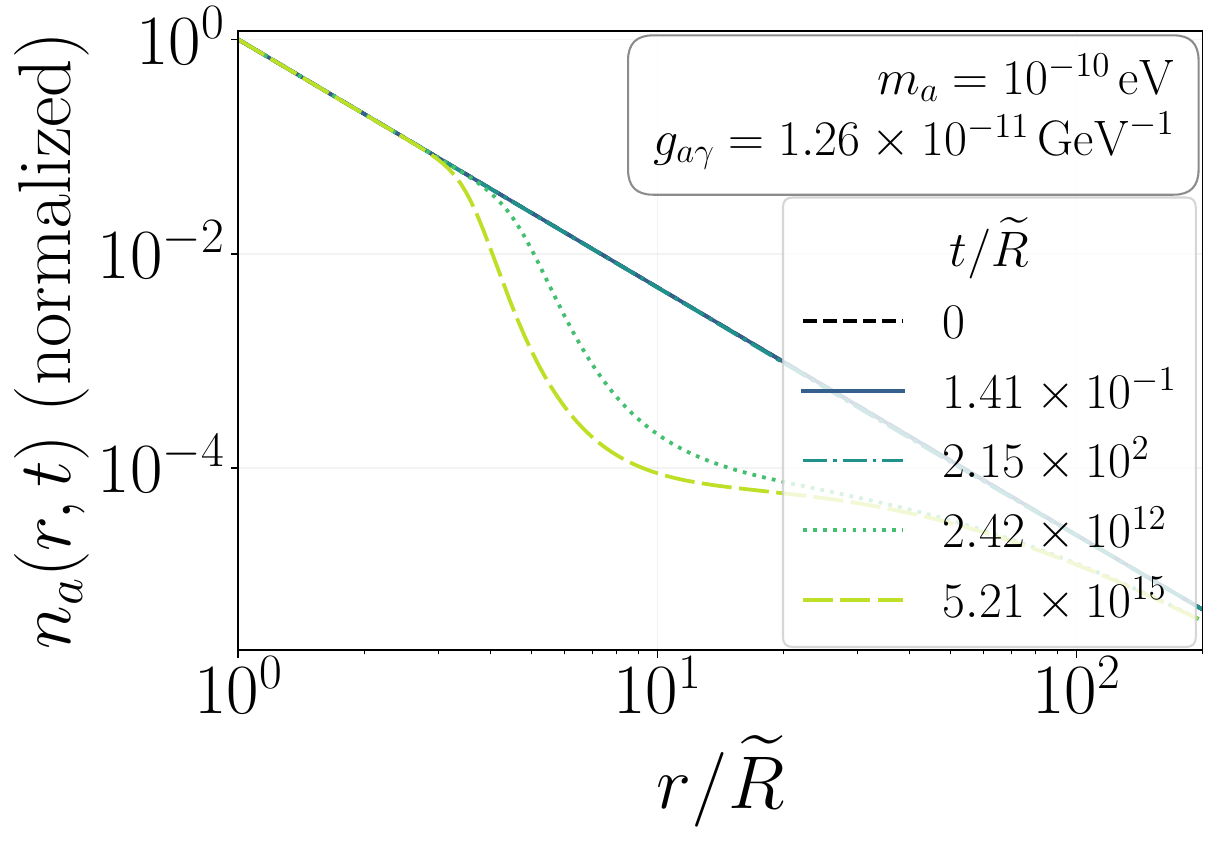}
  \end{subfigure}
  \hfill
  \begin{subfigure}[b]{0.62\textwidth}
    \centering
    \includegraphics[width=\textwidth]{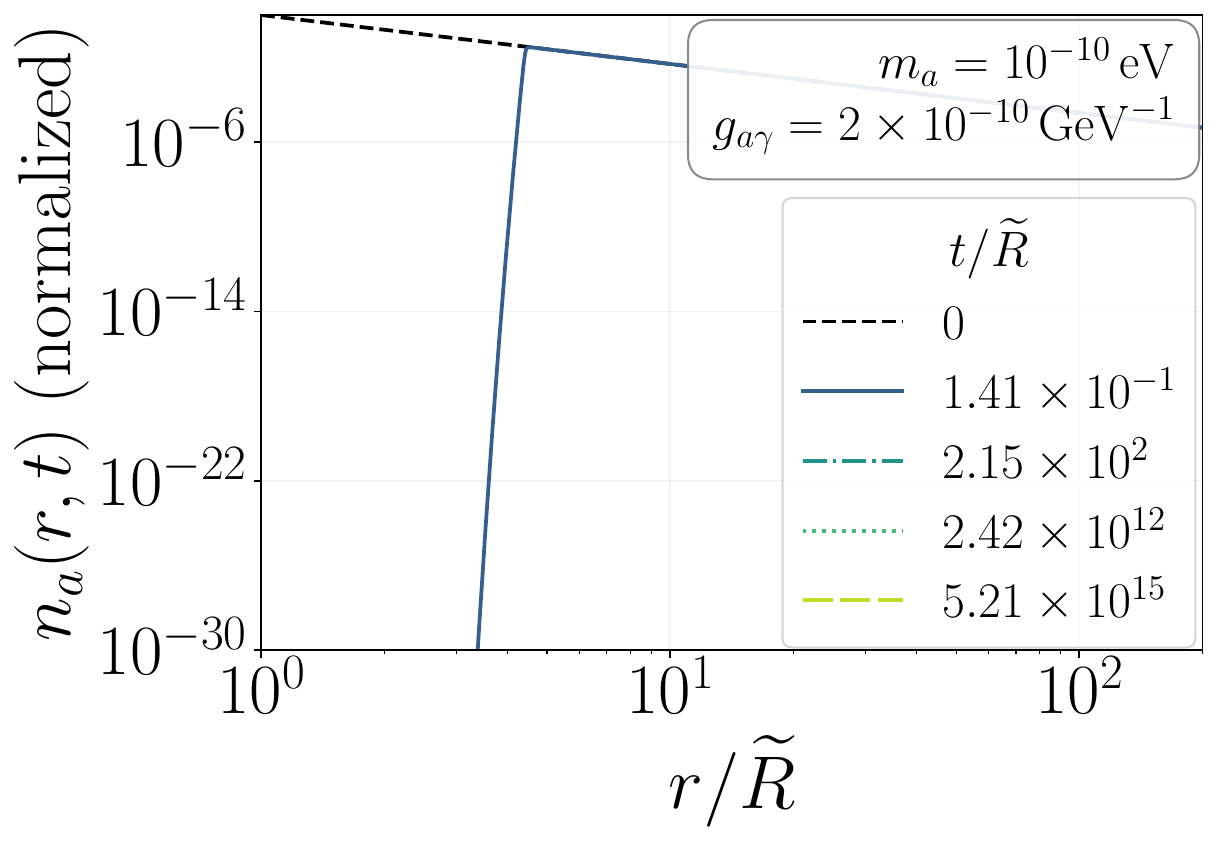}
  \end{subfigure}
  
  \caption{Evolution of the axion density profile for the benchmark Sgr~A$^{*}$ spike, for an axion mass of $m_a = 10^{-10}~\text{eV}$ and three choices of axion-photon couplings, as indicated in the boxes. The upper and lower panels show the weak- and strong-backreaction regimes, respectively; the middle panel shows instead backreaction happening on timescales comparable to the Hubble time $t_\odot$. The density profiles are normalized to the initial density at the inner boundary. Different colors and line styles identify the snapshot times listed in the legend, which are normalized to $\tilde R$. The evolution illustrates the depletion of the spike due to stimulated photon production.
  }
  \label{fig:axion_density_all}
\end{figure}

\begin{figure}
  \centering
  \includegraphics[width=0.9\textwidth]{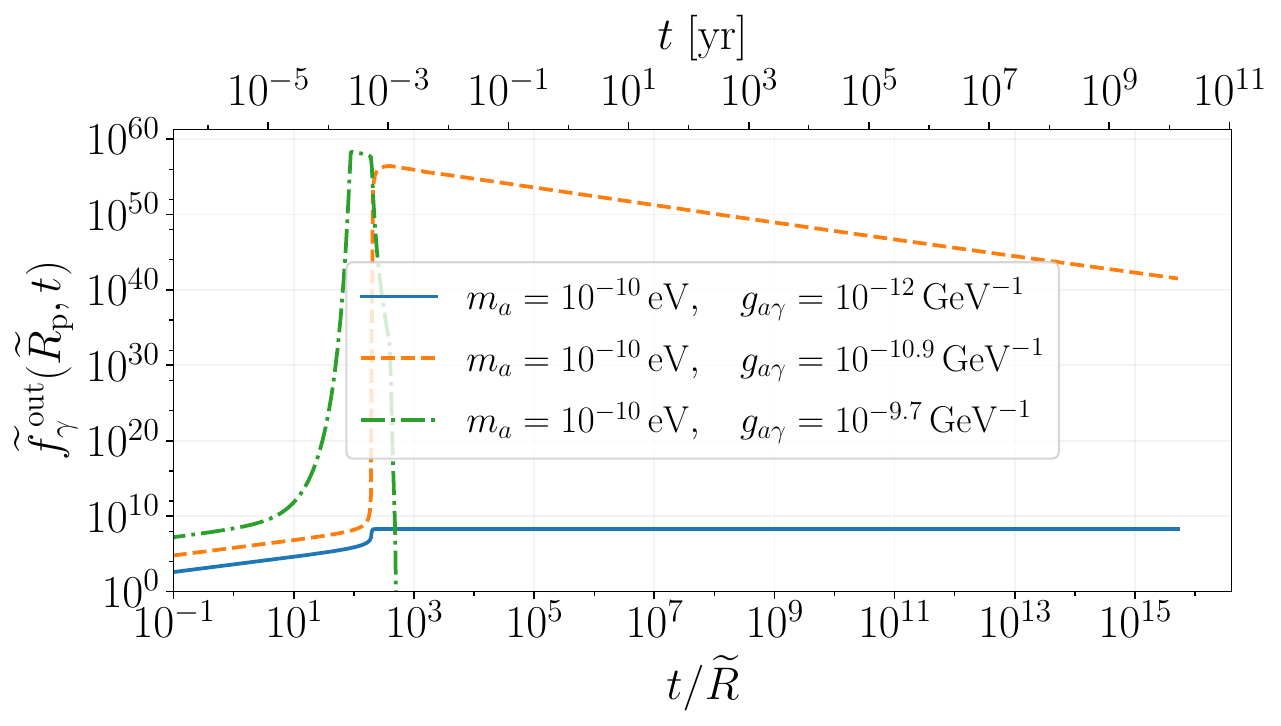}
  \caption{Time evolution of the enhanced outgoing photon PSD at the probe radius $\tilde R_\text{p}\equiv200\tilde R$, for the axion mass $m_a = 10^{-10}~\text{eV}$ and three representative photon couplings in the benchmark Sgr~A$^{*}$ spike. The parameter choices are indicated in the legend and distinguished by color and line style. Time is expressed in units of $\tilde R$. The resulting curves illustrate the competition between photon amplification and axion depletion. The initial rise below $t \sim 2 \tilde R_{\rm p}$, i.e. $t/\tilde R \lesssim 400$, is an artificial transient associated with our numerical prescription, in which the evolution is switched on at $t=0$ for an already established DM spike, and should not be interpreted as a physical prediction for the onset of the signal. }
  \label{fig:outphot}
\end{figure}

To illustrate the competition between photon amplification and axion depletion more explicitly, we study the time evolution of the axion density and the outgoing photon PSD for $m_a=10^{-10}\,\mathrm{eV}$ and three representative values of $g_{a\gamma\gamma}$. These correspond to the regimes of weak backreaction, intermediate backreaction within the amplification band, and strong backreaction. The results are shown in Fig.~\ref{fig:axion_density_all}, while the corresponding time evolution of the outgoing photon PSD is presented in Fig.~\ref{fig:outphot}.
For computational convenience, we restrict the numerical evolution to radii $r\leq\tilde R_\text{p}$, with the \textit{probe} radius defined as $\tilde R_\text{p}\equiv200\,\tilde R$, rather than extending the calculation all the way to $R_\odot$. Indeed, as shown in Sec.~\ref{subsec:spike}, the amplification is strongly dominated by the innermost regions of the DM spike, and the additional gain accumulated between $\tilde R_\text{p}$ and $R_\odot$ is negligible. Neglecting further propagation effects, the photon PSD reaching Earth is therefore well approximated by its value at $\tilde R_\text{p}$, evaluated at the corresponding earlier time to account for the photon travel time.

We evolve the system up to $t_\odot$, expressing time in units of $\tilde R$, which indicates the characteristic light-crossing time associated with the inner scale of the spike.
In the weak-backreaction regime, illustrated in the upper panel of Fig.~\ref{fig:axion_density_all}, the initial axion density remains essentially unchanged up to the present time, while the photon PSD undergoes only a modest enhancement, as shown by the solid curve in Fig.~\ref{fig:outphot}.
In the strong-backreaction regime, instead, the amplified photon population rapidly depletes the initial axion density, as shown in the lower panel of Fig.~\ref{fig:axion_density_all}. Here, only the initial density profile and the earliest evolved snapshot are visible, since the subsequent evolution drives the axion density below the displayed range. As a consequence, the spike can no longer sustain substantial photon amplification at late times, leading to a negligible PSD today, represented by the dash-dotted curve in Fig.~\ref{fig:outphot}.
The most favorable situation occurs within the amplification band of Fig.~\ref{fig:bands}. In this intermediate regime, the photon PSD becomes sufficiently large to induce appreciable backreaction on timescales comparable to the Hubble time, but not so large as to exhaust the axion population much earlier. As a result, a significant photon enhancement can still be present today. We illustrate the corresponding evolution of the axion density in the middle panel of Fig.~\ref{fig:axion_density_all}, while the time dependence of the outgoing photon PSD is shown in Fig.~\ref{fig:outphot}.
An interesting feature of the density evolution is the characteristic \textit{inverse-donut} shape of the depleted region, particularly evident in the middle panel of Fig.~\ref{fig:axion_density_all}. This radial structure arises from the interplay between photon propagation, exponential amplification, and the local depletion of axions. Indeed, photons can travel a non-negligible distance before their PSD becomes sufficiently large to induce significant backreaction. Consequently, the region of strongest depletion need not coincide with the region of highest initial axion density.
However, note that local transport, which we have neglected in this analysis, may efficiently redistribute the DM on timescales much shorter than $t_\odot$. Therefore, while these results are instructive, we do not claim that the spatial distribution in Fig. \ref{fig:axion_density_all} accurately depicts what should be realistically expected.
A more detailed investigation of the spatial features would therefore be an interesting direction for future work.

\noindent
The initial rise of the photon PSD in Fig.~\ref{fig:outphot} is a consequence of our numerical prescription, in which the DM spike is assumed to be initially established and the evolution is switched on at $t=0$. In the weak- and intermediate-backreaction regimes, the signal grows until $t/\tilde R\sim 2\tilde R_{p}$, corresponding approximately to the time required for photons to traverse the entire grazing trajectory within the computational domain. At this point, photons reaching the probe radius have experienced the maximum available amplification. In the strong-backreaction regime, instead, the signal reaches its maximum at earlier times, as the larger coupling allows substantial amplification, and consequently significant axion depletion, to develop over shorter propagation distances. The initial rise should therefore be interpreted as a transient associated with our choice of initial conditions, rather than as a physical prediction for the time evolution of the signal.

One may notice that the gain in Eqs.~\eqref{eq:kfinm} and~\eqref{eq:rhospren} depends only on the combination $g_{a\gamma\gamma}^2/m_a$. It may therefore seem surprising that the photon PSD varies substantially along the band in Fig.~\ref{fig:bands}, even when this combination remains approximately constant. The reason lies in the local depletion timescale in Eq.~\eqref{eq:teff}. Indeed, the outgoing and ingoing photon populations produce significant backreaction on timescales comparable to $t_\odot$ when, approximately,
\begin{equation}
    \tilde f_\gamma^\text{out} \gtrsim \tilde f_\gamma^\text{crit} \qquad 4\pi \left(\frac{r}{\tilde R}\right)^2\tilde f_\gamma^\text{in} \gtrsim \tilde f_\gamma^\text{crit} \qquad \text{with} \qquad \tilde f_\gamma^\text{crit}(r) \equiv \frac{2\pi}{\Gamma_a t_\odot}  \left(\frac{r}{\tilde R}\right)^2 ,
\end{equation}
where the second expression assumes $r\gg\tilde R$. These estimates follow directly from the two angular contributions in Eq.~\eqref{eq:teff}, considering each separately. Recalling Eq.~\eqref{eq:Gpert}, we immediately find that $\tilde f_\gamma^\text{crit}\propto g_{a\gamma\gamma}^{-2} m_a^{-3}$. Thus, a DM population composed of lighter and more weakly coupled axions can sustain a larger PSD of stimulating photons before undergoing appreciable depletion. This is directly related to the longer perturbative lifetime of such axions, as given by Eq.~\eqref{eq:Gpert}. Consequently, although the initial amplification is mainly governed by $g_{a\gamma\gamma}^2/m_a$, the onset of backreaction depends on a different combination of $g_{a\gamma\gamma}$ and $m_a$. This explains why the relic photon PSD tends to be larger toward the lower-mass end of the band in Fig.~\ref{fig:bands}.

Moreover, in Fig.~\ref{fig:bands} we overlay the curve $\tilde\Theta=1$, with $\tilde\Theta$ defined in Eq.~\eqref{eq:tildeTheta}. For this estimate, we adopt $\rho_a=\rho_{\rm BH}$ and $v_0\sim0.1$, representative of the high densities and relatively large velocity dispersions encountered in the innermost spike region.\footnote{Strictly speaking, the condition $\tilde\Theta=1$ depends on radius, since both the axion density and the velocity dispersion vary throughout the spike. Evaluating it using the peak density and a representative inner velocity dispersion therefore provides only an indicative estimate of the transition between the coherent and incoherent regimes.} As discussed in the introduction and analyzed in detail in our companion paper~\cite{Smarra:2026oxa}, the Boltzmann description is applicable in the incoherent regime, characterized by $\tilde\Theta\ll1$. Figure~\ref{fig:bands} indicates that the phenomenologically relevant band for our Sgr~A$^*$ benchmark lies predominantly within this regime, supporting the use of the Boltzmann framework adopted throughout this work.
Finally, we indicate in Fig.~\ref{fig:bands} an illustrative plasma-frequency scale, taking $2\,\omega_{\rm pl}\sim10^{-8}\,\mathrm{eV}$ as a benchmark for the environment around Sgr~A$^*$. In a cold, approximately unmagnetized plasma, the decay into two propagating photons requires $m_a\gtrsim2\,\omega_{\rm pl}$. As discussed before, the location of this threshold is uncertain; a more accurate characterization of the plasma environment would therefore be needed to establish the accessible axion mass range.
For our benchmark Sgr~A$^*$ spike, the parameter region where substantial amplification persists despite backreaction is largely excluded by existing experimental constraints~\cite{AxionLimits}. In Fig.~\ref{fig:bands}, we indicate this region with hatching, using an envelope of the exclusion bounds compiled in the AxionLimits GitHub repository~\cite{AxionLimits}.
Although the proposed mechanism would provide a complementary observable, it is interesting to investigate whether more favorable astrophysical environments could allow us to explore currently unconstrained regions.

Within the framework of DM spikes, the analysis of Sec.~\ref{subsec:spike} shows that increasing the central density enhances the gain and allows the corresponding band to shift toward smaller axion-photon couplings. In particular, smaller BHs typically translate to higher peak densities. To illustrate this, we substitute the adiabatic relations in Eq.~\eqref{eq:gsp} into the spike profile of Eq.~\eqref{eq:rhosp}. For fixed halo parameters $\rho_s$ and $r_s$, and adopting $\gamma=1$, we formally obtain
\begin{equation}\label{eq:mdep}
    \rho_\text{BH} \propto M_\text{BH}^{-5/3}\Rightarrow G_\text{max} \propto M_\text{BH}^{-2/3}\qquad \text{for}~R_\text{sp}\ll r_s,
\end{equation}
where we have used Eq.~\eqref{eq:gain}.
Equation~\eqref{eq:mdep} shows that the gain increases as the BH mass decreases, although less rapidly than the peak density itself, because the characteristic length over which amplification develops also becomes smaller. Since the gain depends quadratically on $g_{a\gamma\gamma}$, the coupling required to obtain a fixed gain scales approximately as $g_{a\gamma\gamma}\propto M_\text{BH}^{1/3}$ for $R_\text{sp}\ll r_s$ at fixed axion mass and halo parameters. Thus, decreasing the BH mass shifts the amplification band towards smaller couplings. 
Motivated by this observation, we consider an idealized IMBH with $M_\text{IMBH} = 10^4~\text{M}_\odot$ and peak DM density $\rho_\text{BH} \sim 6 \cdot 10^{23}~\text{GeV}/\text{cm}^3$. The parameters adopted to obtain this spike density are $\log_{10}[\rho_s/(\text{GeV}/\text{cm}^3)] \sim 0.12$, $\log_{10}(r_s/\text{pc}) \sim 2.7$, and $\gamma=1$, yielding a spike radius $R_\text{sp} \sim 3~\text{pc}$. These parameters correspond to a NFW halo with virial mass $M_{200}=10^8~\text{M}_\odot$ and concentration $c_{200}\equiv r_{200}/r_s=20$, where $r_{200}$ is the radius enclosing a mean density equal to 200 times the critical density of the Universe today, and $M_{200}$ is the corresponding enclosed mass. The adopted concentration is motivated by the extrapolation of the mass-concentration relation of Ref.~\cite{Dutton_2014}, which predicts $c_{200}\sim 21$ at this halo mass. We conservatively adopt the slightly lower value $c_{200}=20$ to qualitatively account for the flattening of the mass-concentration relation expected at low halo masses, as discussed by Ref.~\cite{Sanchez_Conde_2014}. We remark, however, that these parameters are chosen for illustrative purposes, rather than being inferred from observations of a specific IMBH environment. 

\begin{figure}
  \centering
  \includegraphics[width=0.8\textwidth]{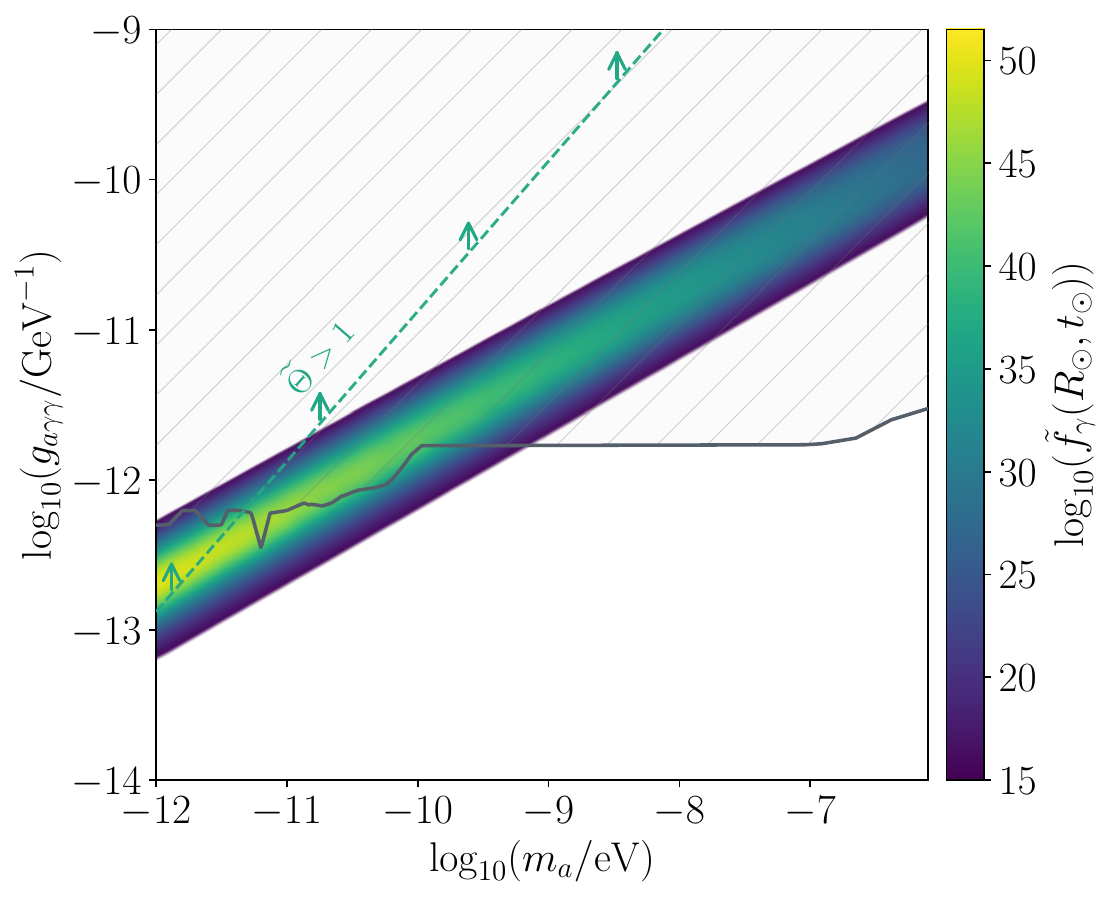}
  \caption{Same as Fig.~\ref{fig:bands}, but for the illustrative IMBH spike with $M_{\rm IMBH}=10^4\,\text{M}_\odot$ and $\rho_{\rm BH}\sim
    6\cdot10^{23}\,\mathrm{GeV}/\mathrm{cm}^3$. The higher central density shifts the amplification band toward smaller axion-photon couplings. The hatched region indicates parameter space excluded by existing constraints, whose combined exclusion envelope is taken from the AxionLimits repository~\cite{AxionLimits}.
  }
  \label{fig:bandsIMBH}
\end{figure}

The corresponding results are shown in Fig.~\ref{fig:bandsIMBH}.
Comparing them with Fig.~\ref{fig:bands}, we find that the displacement of the amplification band is consistent with the scaling expected for $R_{\rm sp}\ll r_s$.
A further advantage of some IMBH environments may arise from their plasma properties. In particular, IMBHs residing in relatively gas-poor environments, such as certain globular clusters, could be surrounded by plasma with a substantially lower characteristic frequency than that inferred near Sgr~A$^*$~\cite{Freire_2001,Roberts:2016gdo,Abbate_2018}. However, we remark that this possibility depends on the local gas distribution and accretion properties and is not a generic consequence of the lower BH mass. 
For this reason, we do not impose a specific plasma-frequency threshold in Fig.~\ref{fig:bandsIMBH}. We nevertheless retain the observational limitations associated with photon propagation through the interstellar medium, which effectively limits the accessible axion masses to values above $\sim 10^{-12}~\text{eV}$~\cite{Payez_2015, Yao:2017kcp, Galanti_2019}. Depending on the environment, an IMBH spike may therefore provide access to regions of the axion parameter space that are difficult to probe around Sgr~A$^*$.\footnote{DM minispikes around IMBHs may also be less susceptible to some of the dynamical processes that can disrupt spikes around SMBHs~\cite{Bertone:2005, Zhao:2005}.}
An important limitation arises, however, when moving toward smaller axion masses and larger amplification rates. In this region, the condition $\tilde\Theta\ll1$ may cease to hold, and the Boltzmann description becomes unreliable. In particular, when $\tilde\Theta\gtrsim1$, amplification can develop on scales comparable to or shorter than the axion coherence length, and a coherent treatment is required.
As discussed in Ref.~\cite{Smarra:2026oxa}, extrapolating the incoherent kernel into this regime may overestimate the growth rate. For our IMBH benchmark, the curve $\tilde\Theta=1$ approaches or intersects part of the amplification band, indicating that the results in this region should be interpreted with caution. A quantitative analysis would require a description of the transition between the coherent and incoherent regimes.

Since smaller BH masses may be associated with even larger central DM densities, one might be tempted to also consider spikes around stellar-mass BHs. However, the formation conditions underlying the adiabatic GS construction are not generically satisfied in these systems, and we do not directly extrapolate our conclusions to them~\cite{Ireland:2024lye}.

\begin{figure}
  \centering
  \includegraphics[width=0.8\textwidth]{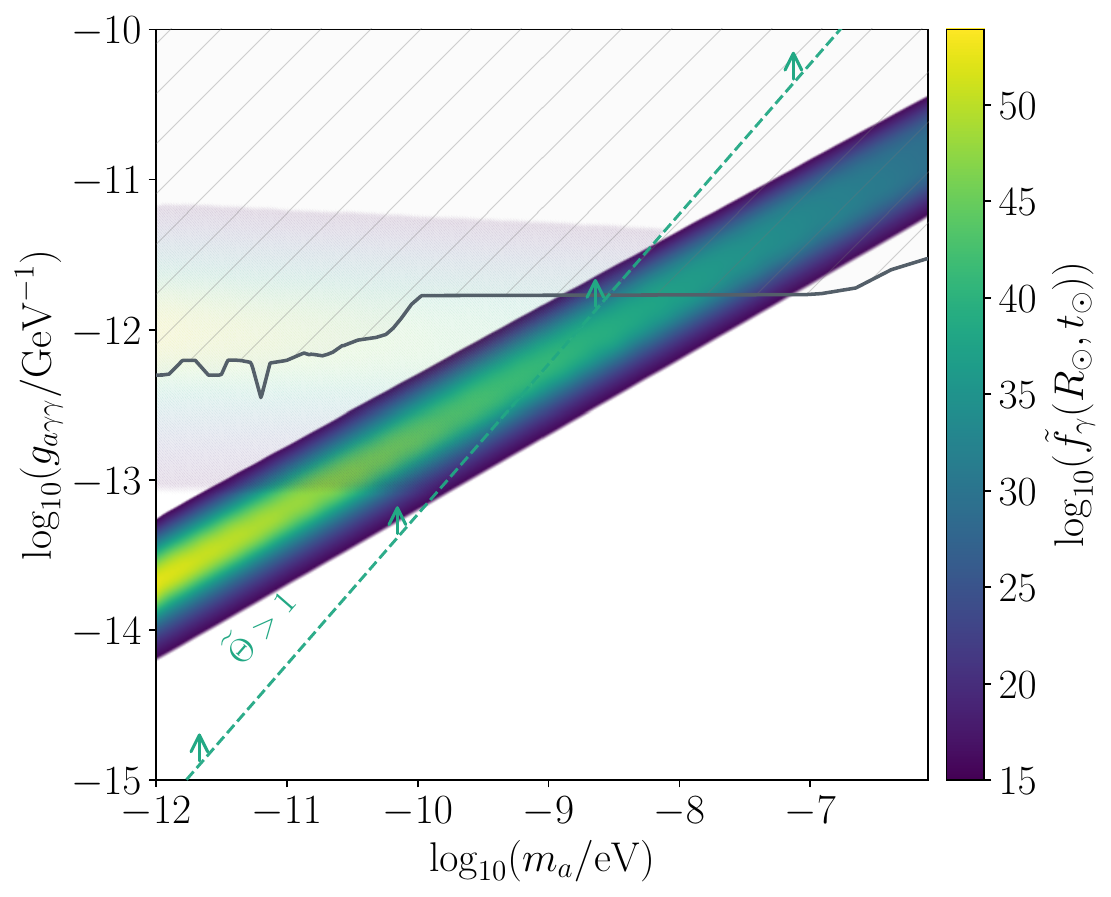}
  \caption{  Same as Fig.~\ref{fig:bands}, but for a PBH spike with
$M_{\rm PBH}=10\,\text{M}_\odot$ and $\rho_{\rm PBH}\sim3\cdot10^{28}\,\mathrm{GeV}/\mathrm{cm}^3$. The coherent, faded band is estimated by rescaling the incoherent result according to Eq.~\eqref{eq:compar}. The shaded region indicates the low-mass range in which the wave nature of axion DM becomes relevant. The hatched region indicates parameter space excluded by existing constraints, whose combined exclusion envelope is taken from the AxionLimits repository~\cite{AxionLimits}.
  }
  \label{fig:bandsPBH}
\end{figure}

A particularly interesting alternative is provided by PBHs, around which dense DM spikes may form already during radiation domination~\cite{Eroshenko_2016, Ireland:2024lye, Amaral:2026pis}. 
If PBHs exist, they may grow a spike profile with a scaling of $\rho_{\rm sp}\propto r^{-9/4}$~\cite{Bertschinger:1985pd}, corresponding to $\gamma_{\rm sp}=9/4$ in our notation. Such configurations can reach extremely high central densities. 
This is supported by a recent analysis, Ref. \cite{Amaral:2026pis}, which derived spike growth starting from a non-thermal, misalignment-produced population of axions with realistic adiabatic and isocurvature perturbations.
However, while Ref. \cite{Amaral:2026pis} supports $r^{-9/4}$ scaling, the behavior of the innermost region is largely unknown, and may flatten to some undetermined degree because angular momentum permits few axions to approach further. Having noted this modeling uncertainty, we here present results assuming $\gamma=9/4$ growth down to the innermost stable orbit of $r_{\rm ISCO}=3\,r_{\rm BH}$.
For concreteness, we consider a benchmark PBH with mass $M_{\rm PBH}=10\,M_\odot$ and adopt a density normalization $\rho_{\rm BH}=3\cdot10^{28}\,\mathrm{GeV/cm^3}$ at $r_{\rm ISCO}$, obtained by extrapolating the $\rho_a\propto r^{-9/4}$ profile of \cite{Amaral:2026pis} down to this radius. For notational convenience, in the following we identify $\tilde R=r_{\rm ISCO}$ for this PBH benchmark.
The corresponding results are presented in Fig.~\ref{fig:bandsPBH}. As expected, the much larger central density shifts the amplification band toward smaller axion-photon couplings relative to both the Sgr~A$^*$ and IMBH benchmarks, potentially reaching regions of parameter space that remain unconstrained. 
Assuming that $\gamma_{\rm sp}=9/4$ scaling can be extended to such yet smaller scales, Ref. \cite{Choi:2026lcy} also finds that at sufficiently small axion masses, the de Broglie wavelength of axion DM may lead to a bound soliton-like solution, terminating the $\gamma_{\rm sp}=9/4$ scaling. For our $M_{\rm PBH}=10 M_\odot$ benchmark, we estimate such wave effects to become important below $m_a \sim 10^{-11}~\text{eV}$, and we shade this region in Fig.~\ref{fig:bandsPBH}.
Note that because Ref. \cite{Choi:2026lcy} focuses on PBH mass ranges lighter than those discussed here, that study is generically more vulnerable to the profile flattening pointed out in \cite{Amaral:2026pis}, except for limits of very low axion masses, $m_a < 4.8\cdot 10^{-10} \text{ eV}\  (M_\odot/M_{\rm PBH})$, in which their soliton core solution reduces the discrepancy.

However, a substantial portion of this region lies outside the validity range of the Boltzmann description, as indicated by $\tilde\Theta\gtrsim1$. In this regime, a coherent analysis, for instance based on the Mathieu equation or the corresponding Maxwell equations, should be employed instead of extrapolating the incoherent growth rate.
Although we do not perform a complete coherent calculation here, we can obtain a qualitative estimate of how the amplification band may shift by comparing the characteristic growth rates in the two regimes.
As discussed in Ref.~\cite{Smarra:2026oxa} (and references therein), the coherent growth rate of the photon PSD is
\begin{equation}\label{eq:kcoh}
    K_\text{coh} = 2\,\kappa \equiv \frac{g_{a\gamma\gamma}\sqrt{\rho}_a}{\sqrt{2}},
\end{equation}
where the factor of two accounts for the distinction between the growth of the electromagnetic field amplitude and that of the photon PSD. Equating this expression to the incoherent kernel in Eq.~\eqref{eq:kfinm}, we obtain
\begin{equation}\label{eq:compar}
    g_{a\gamma\gamma}^\text{coh} \sim \frac{\sqrt{\pi}}{4}\frac{\sqrt{\rho}_a}{m_a v_0} \left(g_{a\gamma\gamma}^\text{inc}\right)^2.
\end{equation}
Here, $g_{a\gamma\gamma}^{\rm inc}$ denotes the coupling inferred using the incoherent kernel, while $g_{a\gamma\gamma}^{\rm coh}$ is the coupling that would yield the same local growth rate within the coherent approximation.
Fixing $\rho_a$ and $v_0$ to representative values, which we take to be the peak density and $v_0\sim0.1$, Eq.~\eqref{eq:compar} provides a simple prescription for estimating the displacement of the band when the coherent growth rate is used.
In Fig.~\ref{fig:bandsPBH}, we therefore show an illustrative coherent-regime estimate obtained by applying Eq.~\eqref{eq:compar} to the portion of the incoherent band where $\tilde\Theta>1$. 
Notice that, since the incoherent band approximately follows $g_{a\gamma\gamma}^{\rm inc}\propto m_a^{1/2}$, Eq.~\eqref{eq:compar} suggests that the corresponding coherent band should be approximately independent of the axion mass. However, this scaling is not exact once backreaction is included. Indeed, as discussed above, the depletion rate depends explicitly on $\Gamma_a\propto g_{a\gamma\gamma}^2m_a^3$, introducing an additional dependence on the axion mass beyond that of the gain alone. Consequently, the rescaled coherent band may retain a residual mass dependence, as indeed seen in Fig.~\ref{fig:bandsPBH}. We emphasize that this procedure provides only an approximate mapping between the growth rates in the two regimes. In particular, the backreaction in the coherent regime would need to be computed self-consistently, and the rescaled band should therefore be regarded as an indicative estimate rather than a quantitative prediction. A reliable quantitative assessment would require following the transition between the coherent and incoherent regimes, as developed in Ref.~\cite{Smarra:2026oxa}.
Nevertheless, the previous results suggest that DM spikes around PBHs are potentially interesting environments for stimulated photon amplification, with prospects extending into previously unexplored regions of parameter space.
Note that in Ref. \cite{Choi:2026lcy}, parts of the parameter space discussed falls within the $\tilde\Theta > 1$ regime in which the Boltzmann formalism does not apply. For example, we find $\tilde\Theta \sim \mathcal{O}(10)$ in the core of their Sec. 3 benchmark halo.

Let us conclude with a few remarks concerning the limitations of our analysis.
First, throughout this section we have assumed that an initial DM spike is already present, and subsequently followed its possible depletion due to stimulated photon production. While this provides a reasonable description when backreaction is negligible or develops only at late times, it may become inaccurate when the depletion timescale is much shorter than the characteristic spike formation time.
In this case, stimulated decay could affect the formation of the spike itself, preventing the density from reaching the values predicted by the unperturbed profile. A self-consistent calculation would therefore need to follow the simultaneous evolution of the spike and the photon population.
The low-backreaction region of our analysis is not expected to be substantially affected by this limitation. Likewise, the bright portions of the bands in Figs.~\ref{fig:bands}-\ref{fig:bandsIMBH}-\ref{fig:bandsPBH}, where the depletion timescale is comparable to the assumed evolution time, may remain qualitatively similar. 
At larger couplings, however, the evolution could be substantially different, as the DM density may become regulated by the competition between spike formation and axion depletion. Such a scenario might still support a non-negligible photon population at late times, even where our present calculation predicts a strongly depleted spike.
Investigating this possibility requires a self-consistent treatment of spike formation and stimulated decay, which we leave for future work.

A second limitation concerns the inverse-decay process $\gamma\gamma\to a$, which we have neglected throughout our analysis. The very large photon PSD that can develop in some regions of parameter space suggests that inverse decays may eventually become important, particularly in the densest regions of the spike. In this regime, they may compete with stimulated photon production and modify the resulting evolution. Their inclusion represents another interesting direction for future investigation.

Finally, we have neglected the possible absorption of photons by the plasma surrounding the BH. In particular, free-free~\cite{condon2016essential} and synchrotron absorption~\cite{Leung_2011} could significantly attenuate the outgoing photon signal and potentially suppress the amplification mechanism itself. The relevance of these effects depends sensitively on the local plasma properties, particularly the electron density, temperature, and magnetic field~\cite{EventHorizonTelescope:2022urf}, which may vary substantially with radius and between different BH environments. A quantitative assessment would therefore require a detailed model of the plasma surrounding each BH, which lies beyond the scope of our exploratory analysis.

As discussed toward the end of Sec.~\ref{subsec:zm}, observable quantities involve integrations over finite frequency and angular intervals. In the following section, we therefore investigate how the photon PSD obtained here translates into potentially observable signals.

\section{Detectability}\label{sec:detect}
In this section, we explore the detectability of our signal with radio telescopes with a simple treatment. In Appendix~\ref{app:spectral}, we derive the following expression for the observable flux density at frequency $\nu$
\begin{eqnarray}
    S_\nu^{\rm bkg} &=& 4\pi\nu^3f_0(\nu)\, \Omega_B \label{eq:bkg_main}\\
    S_\nu^{\rm decay} &=& \frac{\Gamma_a}{4\pi}\,\int d\Omega\,B(\Omega)\int_0^\infty dl\,\rho_a(l,\Omega)\,(1+2f_0(\nu,l, \Omega))\,\phi(\nu, l)\label{eq:dec_main} \\
    S_\nu^{\rm enh}(t) &=& 4\pi\nu^3\, \tilde f_\gamma(\nu, d , t) \left(\frac{\tilde R}{d}\right)^2
    .\label{eq:enh_main}
\end{eqnarray}
Here $B(\Omega)$ is the beam response of the telescope and $\Omega_B=\int d\Omega\,B(\Omega)$ its solid angle, $l$ is the distance along the line of sight in the direction $\Omega$, $d$ is the distance to the BH, and $\tilde R$ is the inner radius of the spike.
The first term represents the flux from the background photons. The second term is the flux from axion spontaneous and stimulated decay for lines of sight where the gain is small, while the third term represents the exponential enhancement in the inner region of the spike.
Assuming a MB velocity distribution, the spectral line-shape $\phi(\nu, l)$ of the decay line is a Gaussian with width determined by the local velocity dispersion and is defined in Eq.~\eqref{eq:Knu}. We estimate the spectral shape of $S_\nu^{\rm enh}$ below. 

We consider a hypothetical PBH at a distance of $d\sim1~\text{kpc}$ located in a radio-quiet region of the sky, where the only backgrounds are the cosmic microwave and radio synchrotron background.
At our benchmark axion mass of $10^{-6}\,\text{eV}$, corresponding to $\nu_\gamma=121\,\text{MHz}$, these backgrounds give $f_0\sim 10^5$, dominated by the radio background, for which we use the brightness temperature $T\sim30.4\,(\nu/310~\mathrm{MHz})^{-2.66}\,\text{K}$ of Refs.~\cite{Fixsen_2011,Singal:2022jaf}. These contributions to the sky temperature are accounted for in the instrumental sensitivity we quote below.
We furthermore assume that absorption around the PBH is negligible and neglect backreacktion on the spike as well as gravitational redshift.
For this setup, Eq.~\eqref{eq:enh_main} evaluates to 
\begin{eqnarray}
    S_\nu^\text{enh} &\sim& 2.1\cdot10^{-29}~\mathrm{Jy}~\tilde f_\gamma(\nu,d,t)\left(\frac{m_a}{10^{-6}~\text{eV}}\right)^3 \left(\frac{M_{\rm PBH}}{10~\text{M}_\odot}\right)^2 \left(\frac{1~\mathrm{kpc}}{d}\right)^2 ,
    \label{eq:Senh}
\end{eqnarray}
where we have used $ \tilde R=88.6~\text{km}$ for $M_{\rm PBH}=10~\text{M}_\odot$.

The line width can be estimated from Eqs.~\eqref{eq:ina} and~\eqref{eq:kfrequency}, which in terms of the frequency read
\begin{equation}
    K(\nu, r) = \frac{\sqrt{2\pi}}{8} \frac{g_{a\gamma\gamma}^2 n_a(r)}{v_0(r)} \  \exp\left[-\frac{(\nu-\nu_\gamma)^2}{2 \nu_\gamma^2 v_0^2(r)}\right],
\end{equation}
where $\nu_\gamma=m_a/(4\pi)$ is the frequency at the line center.
Using the spike density of Eq.~\eqref{eq:rhosp} with $\tilde R$ replaced by $R_{\rm in}$, and the velocity dispersion of Eq.~\eqref{eq:vdisp}, we obtain 
\begin{equation}
    G(\nu) = 2\int_{R_{\rm in}}^\infty dr\,K(\nu, r) =
\frac{\sqrt{3\pi(\gamma_\text{sp} + 1)}}{2}\frac{g_{a\gamma\gamma}^2}{m_a}\,\rho_{\rm PBH}\tilde R\ E_{\gamma_{\rm sp}-1/2}\left(3(\gamma_{\rm sp}+1)\,\frac{(\nu-\nu_\gamma)^2}{\nu_\gamma^2}\right),
\end{equation}
where 
$E_\mu$ is the generalized exponential integral.
The enhanced line is proportional to $e^{G(\nu)}$, with $G_{\rm max}\equiv G(\nu_\gamma)$ at the line center.
We estimate the line's full width at half maximum (FWHM) by numerically solving $G(\nu) = G_{\rm max} - \ln 2$.
The  numerical solution is well described by FWHM~$\sim 0.27 \nu_\gamma G_{\rm max}^{-0.7}$ 
for $10 < G_{\rm max} < 1000$ for $\gamma_{\rm sp} = 9/4$.

Since the emission is a point source, we evaluate the detectability by the future SKA-O radio interferometer, which will have excellent angular resolution.
Since the signal's FWHM is much broader than the SKA1-Low channel width of $5.4$~kHz (Table~3 of Ref.~\cite{braun2019}), we make a simple sensitivity estimate by comparing the peak value of our signal to the SKA line sensitivity, which we take from Table 6 of Ref.~\cite{braun2019}.
Requiring the peak flux density of Eq.~\eqref{eq:Senh} to exceed $5\,\sigma_L$, where $\sigma_L$ is the line sensitivity for one hour of integration, we obtain the minimum detectable PSD
\begin{equation}
\tilde f_\gamma^{\rm min} \sim 6.3\cdot10^{26}\left(\frac{\sigma}{2.7~\mathrm{mJy}}\right)\left(\frac{10^{-6}~\text{eV}}{m_a}\right)^3 \left(\frac{10~\text{M}_\odot}{M_{\rm PBH}}\right)^2 \left(\frac{d}{1~\mathrm{kpc}}\right)^2,
\label{eq:fmin}
\end{equation}
where $\sigma_L=2.7$~mJy is the value for a 1~hr observation for a channel of width $5.4$~kHz in the band $96$--$132$~MHz. With $f_0\sim10^5$ at this frequency, this corresponds to a gain exponent $G_{\rm max}\sim 49$, for which the line has a FWHM of $0.02\,\nu_\gamma$.

Comparing with Fig.~\ref{fig:bandsPBH}, at this axion mass $\tilde f_\gamma$ exceeds $\tilde f_\gamma^{\rm min}$ only for $g_{a\gamma\gamma}\gtrsim10^{-11}~\text{GeV}^{-1}$, which is in tension with existing constraints~\cite{AxionLimits}. The figure assumes $f_0=10^8$, as stated in Sec.~\ref{subsec:hom}, instead of the $f_0\sim10^5$ adopted here. Since $\tilde f_\gamma$ grows exponentially with $g_{a\gamma\gamma}^2$, this changes the quoted coupling by less than $10\%$.

We also estimate the decay term, Eq.~\eqref{eq:dec_main}.
In the $96$--$132$~MHz band of Table~6 of Ref.~\cite{braun2019}, the quoted sensitivity applies to beams with FWHM between $12.3''$ and $614''$. We take the smallest one, $\theta_{\rm FWHM}=12.3''$, since the enhanced signal is a point source while all other contributions decrease with the beam size. At a distance of 1 kpc, the beam subtends a length of to 0.06~pc, of order of the radius of influence of a $10M_\odot$ BH, i.e. the radius within which the spike mass equals $M_{\rm PBH}$.
The decay line originating from this small region is much narrower than the enhanced line. Its width is set by the velocity dispersion at the edge of the beam, since most of the spike mass within the beam is located there. As the edge lies at a distance $d\,\theta_{\rm FWHM}/2$ from the BH, 
\begin{equation}
    v_0\!\left(\frac{d\,\theta_{\rm FWHM}}{2}\right)\sim2.2\cdot10^{-6}\left(\frac{12.3''}{\theta_{\rm FWHM}}\right)^{1/2} .
\end{equation}
Evaluating Eq.~\eqref{eq:dec_main} numerically as a function of $\nu$, we find that the decay line has a FWHM of $2.2$ times this value, that is $5\cdot10^{-6}\,\nu_\gamma$. Such a line can be resolved in the zoom mode of SKA~\cite{braun2019}, so that, as for the enhanced line, we compare its peak value with the sensitivity.

For a uniform $f_0$, using the velocity dispersion of Eq.~\eqref{eq:vdisp}, the integral over the part of the spike inside the beam gives, at the line center,
\begin{equation}
    S_{\nu_\gamma}^{\rm decay} \sim \frac{\Gamma_a\,(1+2f_0)}{4\pi}\,
    \frac{\xi_\gamma\,\rho_{\rm PBH}\,\tilde R}{\sqrt{2\pi}\,\nu_\gamma\, v_0(\tilde R)}
    \left(\frac{\tilde R}{d}\right)^{\gamma_{\rm sp}-\frac{3}{2}}\left(\frac{\theta_{\rm FWHM}}{2}\right)^{\frac{7}{2}-\gamma_{\rm sp}} ,
    \quad
    \xi_\gamma \equiv \frac{2\pi^{3/2}\,\Gamma\!\left(\frac{2\gamma_{\rm sp}-3}{4}\right)}{\left(\frac{7}{2}-\gamma_{\rm sp}\right)\Gamma\!\left(\frac{2\gamma_{\rm sp}-1}{4}\right)} ,
    \label{eq:Sdecay}
\end{equation}
with $v_0(\tilde R)=1/\sqrt{6(\gamma_{\rm sp}+1)}$.
For $\gamma_{\rm sp}=9/4$, $\xi_\gamma\sim19.4$ and
\begin{equation}
    S_{\nu_\gamma}^{\rm decay} \sim 4\cdot10^{-9}~\mathrm{Jy}\left(\frac{g_{a\gamma\gamma}}{10^{-11}~\text{GeV}^{-1}}\right)^2\left(\frac{m_a}{10^{-6}~\text{eV}}\right)^2\left(\frac{1+2f_0}{2\cdot10^{5}}\right)\left(\frac{\theta_{\rm FWHM}}{12.3''}\right)^{5/4}\left(\frac{1~\mathrm{kpc}}{d}\right)^{3/4} .
\end{equation}
This is several orders of magnitude below the detection threshold. The decay term is therefore negligible.

\section{Conclusions}\label{sec:concl}
In this work, we have investigated Bose-enhanced stimulated axion decay into two photons within a kinetic framework based on the Boltzmann transport equations, focusing on the incoherent regime. We have derived the photon amplification kernel and obtained an analytical expression for the growth rate assuming a MB axion distribution, demonstrating its agreement with the classical-field approach based on the modified Maxwell equations. In particular, the two approaches predict the same exponential amplification of the photon population, once the distinction between the electromagnetic field amplitude and the photon PSD is properly accounted for.

We have then explored the phenomenological implications of this mechanism in dense axion DM environments. While the local Galactic DM density is insufficient to produce appreciable photon amplification, the much larger densities potentially reached in DM spikes surrounding BHs can significantly enhance stimulated emission. We have also investigated the impact of gravitational redshift, showing that this effect does not necessarily prevent exponential amplification, since the finite axion velocity dispersion allows photons to remain resonant over appreciable propagation distances. Consequently, a significant fraction of the exponential gain can develop before gravitational detuning becomes effective.

An essential ingredient of our analysis is the backreaction of stimulated decay on the axion population. By numerically solving the coupled evolution equations for the photon PSD and the axion density, we have shown that the competition between photon amplification and axion depletion plays a crucial role in determining the signal surviving until the present epoch. While sufficiently small axion-photon couplings lead to negligible amplification, larger couplings can induce rapid depletion of the initial DM spike, suppressing photon production at late times. 
If the enhanced decay is fast compared to cosmological time, then it should be expected to play a role in the formation or earlier evolution of the DM density profile.
Since much of the parameter space corresponding to such large couplings is already constrained by existing experiments, we leave a self-consistent treatment of this regime for future work. Within our framework, we identify a  band in the axion mass–photon coupling parameter space where substantial photon amplification can persist until today.

We have illustrated these results for DM spikes surrounding SMBHs, IMBHs and PBHs. For our benchmark spike around Sgr~A$^*$, the region of significant amplification largely overlaps with parameter space already constrained by existing experiments. However, the higher DM densities potentially associated with smaller BHs can shift the amplification band toward smaller axion-photon couplings, possibly extending into currently unconstrained regions. In these environments, however, the coherent regime may become relevant, requiring a treatment beyond the Boltzmann description adopted in this work.

Our analysis should be regarded as an exploratory investigation of the implications of stimulated axion decay in dense DM environments. In particular, we have adopted idealized spike profiles and simplifying assumptions concerning photon propagation, gravitational effects, and the evolution of the axion population. A more quantitative assessment, including a self-consistent treatment of these effects, the possible role of inverse decays and the surrounding plasma, and the transition between coherent and incoherent amplification, is left for future work. Nevertheless, our findings highlight the potential of dense DM spikes as astrophysical environments for probing axion-photon interactions and motivate further investigations of their observational signatures.

\paragraph{Note added:}
During the final stages of preparation of this work, Ref.~\cite{Choi:2026lcy} appeared, investigating stimulated axion decay in dense DM halos surrounding PBHs and its implications for the diffuse radio background.
Although the application is different, the authors develop a similar Boltzmann-based treatment. This treatment recovers the characteristic dependence of the photon amplification rate on $g_{a\gamma\gamma}^2$ and the inverse axion velocity dispersion, in agreement with the kernel derived in Sec.~3.
We caution, however, that the transition between the coherent and incoherent regimes is not explicitly addressed in Ref.~\cite{Choi:2026lcy}. In particular, applying our coherence criterion suggests that some of their benchmark configurations satisfy $\tilde\Theta\gtrsim1$, where a coherent-field treatment may be necessary for reliable quantitative predictions.

\section*{Acknowledgments}
The authors thank Luca Di Luzio for collaboration during the early stages of this work. CS thanks Piero Ullio and J\"org J\"ackel for insightful discussions.
CS and PS acknowledge the Leinweber Institute for Theoretical Physics of UC Berkeley and the Lawrence Berkeley National Laboratory for hospitality during the development of this work.
The work of CS and PS was supported by the European Union – NextGeneration EU, mission 4, component 1, CUP C93C24004930006.  This project has received funding from the European Union's Horizon Europe research and innovation programme under the Marie Skłodowska-Curie Staff Exchange grant agreement No 101086085 – ASYMMETRY.
ET is supported by the European Union’s Horizon 2020
research and innovation programme under the Marie Skłodowska-Curie grant agreement No 101204903 (APARAX). CS acknowledges the HPC Cluster at INFN Padova for providing computational resources.
The authors acknowledge the use of ChatGPT and Claude to check derivations, rephrase text, generate figure-related code and develop an adaptive version of the code used to obtain the results presented in Sec.~\ref{sec:back}. The corresponding code is publicly available on GitHub~\cite{AdaptiveSpike}.

\appendix

\section{Photon amplification kernel for a Maxwell-Boltzmann distribution}\label{sec:gen}
We now evaluate the kernel in Eq.~\eqref{eq:kernel} for the isotropic MB axion PSD introduced in Eq.~\eqref{eq:favir}. Integrating over the momentum of the second photon using the three-momentum conserving $\delta$-function, we obtain:
\begin{equation}
    K(\vec{p}_1, \lambda) = \frac{\pi}{2E_1}\int\frac{d\phi\, d\cos\theta \,d|\vec{p}_a| |\vec{p}_a|^2}{(2\pi)^3 2E_a 2 E_2}\delta(E_a - E_1 - E_2) |\mathcal{M}_0|^2 f_a(\vec{p}_a,\lambda),
    \label{eq:Afull}
\end{equation}
where $E_2 = |\vec{p}_a - \vec{p}_1|$.
To evaluate this integral, we choose a coordinate system in which the momentum of the observed photon, $\vec p_1$, points along the $x$-axis. Exploiting the isotropy of the axion distribution, the integrand is independent of the azimuthal angle $\phi$, and we can parametrize the momenta as:
\begin{equation}
    \vec{p}_1 = (E_1, 0, 0) \qquad \vec{p}_a = (|\vec{p}_a|\cos \theta, |\vec{p}_a|\sin \theta,0 ).
    \label{eq:Asome}
\end{equation}
In this reference frame, the energy $E_2$ reads:
\begin{equation}
    E_2 = |\vec{p}_a -\vec{p}_1| =  \sqrt{E_1^2 + |\vec{p}_a|^2 - 2E_1|\vec{p}_a|\cos\theta}.
\end{equation}
The remaining angular integration is conveniently performed using the energy-conserving delta function:
\begin{equation}
    \delta(E_a - E_1 - E_2) = \delta (\sqrt{m_a^2 + |\vec{p}_a|^2}  - \sqrt{E_1^2 + |\vec{p}_a|^2 - 2E_1|\vec{p}_a|\cos\theta} - E_1).
\end{equation}
To this end, we use the identity
\begin{equation}
    \delta (f(x)) = \sum_i \frac{\delta(x-x_i)}{|f'(x_i)|}, 
\end{equation}
where the $x_i$ denote the roots of $f(x_i) = 0$. Solving the energy-conservation condition for $\cos \theta$, we find 
\begin{equation}
    \bar x = \frac{1}{|\vec{p}_a|}\left(E_a-\frac{m_a^2}{2E_1}\right).
    \label{eq:xbar}
\end{equation}
with $\bar x$ labeling the root. The latter is physically allowed only if $|\bar x|\leq1$. Evaluating the Jacobian at $\cos\theta=\bar x$, the $\delta$-function becomes
\begin{equation}
    \delta(E_a - E_1 - E_2) = \frac{E_a - E_1}{E_1 |\vec{p}_a|}\delta (\cos\theta - \bar x).
\end{equation}
The squared matrix element can be similarly expressed in terms of $\cos\theta$:
\begin{equation}
    |\mathcal{M}_0|^2 = 2g_{a\gamma\gamma}^2\left(E_1 E_2 - \vec{p}_1\cdot(\vec{p}_a - \vec{p}_1)\right)^2 = 2 g_{a\gamma\gamma}^2E_1^2 E_2^2\left(1 + \frac{E_1}{E_2} - \frac{|\vec{p}_a|}{E_2}\cos\theta\right)^2.
    \label{eq:moth}
\end{equation}
On the energy-conserving solution, $\cos\theta=\bar x$, this reduces to 
\begin{equation}
    |\mathcal M_0|^2\big|_{\cos\theta=\bar x} =\frac{g_{a\gamma\gamma}^2m_a^4}{2},
\end{equation}
as expected from the Lorentz invariance of the matrix element.
Substituting these expressions into Eq.~\eqref{eq:Afull} and performing the angular integration yields:
\begin{equation}
    K(\vec{p}_1, \lambda) 
    = \frac{g_{a\gamma\gamma}^2 m_a^4}{64\pi E_1^2} \int d|\vec{p}_a|\frac{|\vec{p}_a|}{E_a}f_a(\vec{p}_a(\bar x), \lambda)\Theta(1 - |\bar x|).
    \label{eq:Afggen}
\end{equation}
The Heaviside function enforces the kinematic condition $|\bar x|\leq1$, selecting the axion
momenta that can contribute to the production of a photon with energy $E_1$. Using Eq.~\eqref{eq:xbar}, this condition translates into
\begin{equation}
    E_a \geq E_\text{min} \equiv E_1 + \frac{m_a^2}{4E_1} \qquad |\vec p_a| \geq p_\text{min} \equiv \left|E_1 - \frac{m_a^2}{4E_1}\right|.
    \label{eq:minpe}
\end{equation}
We now specialize to the normalized MB distribution introduced in Eq.~\eqref{eq:favir}, omitting the spatial dependence of $n_a$ and $v_0$ throughout the following calculation and restoring it in the final expression. Substituting it into Eq.~\eqref{eq:Afggen}, we obtain
\begin{equation}
    K(\vec{p}_1,\lambda) = \frac{g_{a\gamma\gamma}^2 m_a^4}{64\pi E_1^2} \int_{p_\text{min}}^\infty d|\vec{p}_a|\frac{|\vec{p}_a|}{E_a}\frac{(2\pi)^{3/2} n_a}{(m_a^2 v_0^2)^{3/2}} \exp \left(-\frac{|\vec{p}_a|^2}{2m_a^2 v_0^2}\right)\label{eq:kerh}.
\end{equation}
Since we are interested in non-relativistic axions, we can approximate $E_a\sim m_a$ in the integrand of Eq.~\eqref{eq:kerh}, neglecting corrections of order $\mathcal O(v_0^2)$. Introducing the dimensionless variable $l\equiv |\vec p_a|^2/(2m_a^2v_0^2)$, the kernel
can then be rewritten as 
\begin{equation}
    K(\vec p_1,\lambda) \sim A(\vec p_1,\lambda) \int_{l_{\rm min}}^\infty dl\,e^{-l} = A(\vec p_1,\lambda)e^{-l_{\rm min}},
    \label{eq:el}
\end{equation}
where
\begin{equation}
    A(\vec p_1,\lambda)  \equiv \frac{\sqrt{2\pi}}{32}  \frac{g_{a\gamma\gamma}^2m_a^2n_a}     {v_0E_1^2},\qquad  l_{\rm min} \equiv
    \frac{p_{\rm min}^2}{2m_a^2v_0^2}.
\label{eq:ina}
\end{equation}
To make the spectral dependence explicit, we introduce the detuning parameter $\delta_1 \equiv 2E_1 - m_a$. For photon energies close to the center of the resonance, $|\delta_1| \ll m_a$, the lower integration limit becomes
\begin{equation}
    l_\text{min} = \frac{\left(E_1 - \frac{m_a^2}{4E_1}\right)^2}{2m_a^2 v_0^2} \sim \frac{\delta_1^2}{2m_a^2 v_0^2}.
\end{equation}
Consequently, to leading order in the non-relativistic expansion, the kernel takes the form
\begin{equation}
    K(\vec p_1,\lambda) \sim A(\vec p_1,\lambda) \exp\left( -\frac{\delta_1^2}{2m_a^2v_0^2}  \right).
    \label{eq:kfrequency}
\end{equation}
This result explicitly shows that the growth rate is exponentially suppressed away from the central photon energy $E_1=m_a/2$, over a characteristic energy range set by the axion velocity
dispersion, $|\delta_1|\sim m_av_0$. The same Gaussian suppression is found in the Maxwell-based treatment of Ref.~\cite{Smarra:2026oxa} in the incoherent regime.
At the center of the resonance, $ \delta_1=0$, we finally obtain
\begin{equation}
    K(\vec{p}_1,\lambda)\sim \frac{\sqrt{2\pi}}{8} \frac{g_{a\gamma\gamma}^2n_a(\lambda)}{v_0(\lambda)},
\label{eq:kfin}
\end{equation}
where we have restored the dependence of both $n_a$ and $v_0$ on the affine parameter $\lambda$. 
Remarkably, the result obtained by explicitly integrating over a MB distribution closely agrees with the n\"aive estimate in Eq.~\eqref{eq:know}, reproducing the same parametric dependence and differing only by an $\mathcal{O}(1)$ numerical factor. As discussed in the main text, it also agrees with the incoherent growth rate obtained in the companion paper~\cite{Smarra:2026oxa}, once the distinction between the growth of the photon field amplitude and that of the PSD is taken into account.

\section{Dark matter spike profiles and velocity distributions}\label{app:cuspy}

In this Appendix, we provide the details underlying the benchmark DM spike calculation of Sec.~\ref{subsec:spike}. We first review how the parameters $\rho_s$ and $r_s$ of the gNFW profile are determined from Galactic observations, and then derive the radial velocity dispersion within the spike using the isotropic Jeans equation. Finally, in App.~\ref{app:isotr}, we compare the MB ansatz adopted in the main text with the isotropic stationary PSD describing the spike profile. 

\subsection{Spike density profile}
The gNFW profile in Eq.~\eqref{eq:gnfw} depends on three parameters: $\gamma, \rho_s$ and $r_s$. Once the slope $\gamma$ is specified, the remaining two parameters can be determined by matching the local DM density and the enclosed Galactic halo mass.
Following Ref.~\cite{Cirelli:2010xx}, we impose
\begin{equation}\label{eq:normcond}
    \rho_\text{gNFW}(R_\odot) = \rho_\text{DM} \qquad 4\pi \int_{0}^{60~\text{kpc}} dr~r^2 \rho_\text{gNFW}(r) = M_{60},
\end{equation}
where we adopt $R_\odot = 8.2~\text{kpc}$, $\rho_\text{DM} = 0.4~\text{GeV}/\text{cm}^3$ and $M_{60} \equiv 4.7 \cdot 10^{11}~\text{M}_\odot$.  These numerical values are taken from Ref.~\cite{McMillan:2017} and are consistent with those employed in the analysis of S-stars orbits in Ref.~\cite{Shen:2023kkm}, which we are referring to in the main text. For our benchmark choice $\gamma = 0.8$, solving Eq.~\eqref{eq:normcond} yields $r_s \sim 12.5~\text{kpc}$ and $\rho_\text{s} \sim 0.87~\text{GeV}/\text{cm}^3$. 
Substituting these parameters into Eq.~\eqref{eq:gsp}, we obtain the corresponding spike slope and radius
in the adiabatic GS model, namely $\gamma_{\rm sp}=37/16$ and $R_{\rm sp}=25.2\,\mathrm{pc}$, as quoted in Eq.~\eqref{eq:combi}. The spike radius differs slightly from the value $R_{\rm sp}=26.3\,\mathrm{pc}$
reported in Table~B1 of Ref.~\cite{Shen:2023kkm}. This small difference has a negligible impact on
our benchmark analysis.
We emphasize that the inferred halo parameters are subject to significant astrophysical uncertainties: variations of the local density, halo mass and assumed profile lead to different $r_s$ and $\rho_s$. For instance, an alternative normalization often used in the literature~\cite{Cirelli:2010xx} adopts $R_\odot = 8.33~\text{kpc}$ and $\rho_\text{DM} = 0.3~\text{GeV}/\text{cm}^3 $, yielding $r_s \sim 24.5~\text{kpc}$ for a standard NFW profile with $\gamma = 1$. A systematic exploration of these uncertainties is beyond the scope of
the present work. Here, we adopt a representative benchmark to illustrate the framework developed in the main text.

\subsection{Velocity dispersion}
We now turn to the radial velocity dispersion associated with the spike profile. For a stationary, spherically symmetric collisionless system, the Jeans equation~\cite{Lokas_2001}:
\begin{equation}
    \frac{1}{\rho_\text{sp}(r)}\frac{d}{dr}\left(\rho_\text{sp}(r)\sigma_r^2\right) + 2\beta \frac{\sigma^2_r}{r} = -\frac{d\Phi}{dr},
    \label{eq:jeans}
\end{equation}
where $\sigma_r$ denotes the radial velocity dispersion and $\beta$ is the velocity anisotropy parameter. For our analytical estimates, we assume an isotropic velocity distribution, corresponding to $\beta=0$. Neglecting baryonic contributions for the moment, the gravitational potential is sourced by the central SMBH and the surrounding DM spike, so that
\begin{equation}
    \frac{d\Phi}{dr}=   \frac{G M_\text{BH}}{r^2} + \frac{G M_\text{sp}(<r)}{r^2},
    \label{eq:Phi}
\end{equation}
where the DM spike mass enclosed within radius $r$ reads
\begin{equation}
    M_\text{sp}(<r) 
    = \frac{4\pi \rho_\text{BH} \tilde R^3 }{3-\gamma_\text{sp}}\left[\left(\frac{r}{\tilde R}\right)^{3 - \gamma_\text{sp}} -1\right],
    \label{eq:menc}
\end{equation}
with $\rho_\text{BH}$ the normalization defined in Eq.~\eqref{eq:rhospren}.
Equation~\eqref{eq:menc} applies only within the spike radius. However, since the photon amplification discussed in the main text is dominated by the innermost region of the spike, we restrict our analysis of the velocity dispersion to this region. 
Imposing the boundary condition $\rho_\text{sp}\sigma_r^2 \rightarrow 0 $ as $r\to \infty$, the isotropic Jeans equation admits the formal solution
\begin{equation}
    \sigma^2_r =\frac{1}{\rho_\text{sp}(r)} \int_r^\infty dr'~ \rho_\text{sp}(r')\frac{d\Phi}{dr'}.
    \label{eq:raddisp}
\end{equation}
Using Eq.~\eqref{eq:Phi}, we thus find
\begin{equation}
\begin{split}
    \sigma^2_r = &\frac{1}{\rho_\text{sp}(r)} \left[\int_r^\infty dr'~ \rho_\text{sp}(r')\frac{G M_\text{BH}}{r'^2} +\int_r^\infty dr'~ \rho_\text{sp}(r')\frac{G M_\text{sp}(<r')}{r'^2} \right]\\
    \equiv & ~\sigma_\text{BH, r}^2 + \sigma_\text{sp, r}^2,
\end{split}
\end{equation}
showing explicitly that the contributions from the DM halo and the SMBH add in quadrature. A straightforward integration gives
\begin{equation}
    \sigma_r^2 = \frac{GM_\text{BH}}{\tilde R (\gamma_\text{sp} +1)}\left(\frac{r}{\tilde R}\right)^{-1} + \frac{4\pi G \rho_\text{BH} \tilde R^2 }{3-\gamma_\text{sp}}\left[\frac{1}{2(\gamma_\text{sp} -1)}\left(\frac{r}{\tilde R}\right)^{2-\gamma_\text{sp}} - \frac{1}{\gamma_\text{sp} + 1}\left(\frac{r}{\tilde R}\right)^{-1}\right].
\end{equation}
For the benchmark parameters of Sec.~\ref{subsec:spike}, we obtain the approximate relation
\begin{equation}
    \sigma_r^2 \sim \frac{1}{4(\gamma_\text{sp} + 1)}\left(\frac{r}{\tilde R}\right)^{-1} + 1.4\cdot 10^{-7}\frac{1}{(3 - \gamma_\text{sp})(\gamma_\text{sp}-1)}\left(\frac{r}{\tilde R}\right)^{2-\gamma_\text{sp}},
    \label{eq:disphier}
\end{equation}
where we have retained the leading radial dependence of the DM contribution. Equation~\eqref{eq:disphier} shows that the velocity dispersion within the spike is overwhelmingly dominated by the gravitational potential of the SMBH. Formally extrapolating the inner power-law estimate, the two contributions would become comparable only at $r\sim2\cdot10^8\tilde R\sim150\,\mathrm{pc}$, well beyond the spike radius $R_{\rm sp}=25.2\,\mathrm{pc}$. Consequently, for the region most relevant to stimulated axion decay, we can safely approximate $\sigma_r^2\sim\sigma_{\rm BH,r}^2$. Identifying the MB velocity dispersion parameter with the one-dimensional  radial dispersion, $v_0^2\sim\sigma_r^2$, we recover
\begin{equation}
v_0^2(r) \sim \frac{1}{4(\gamma_{\rm sp}+1)} \left(\frac{r}{\tilde R}\right)^{-1},
\end{equation}
as used in Eq.~\eqref{eq:vdisp} of the main text.

Let us conclude with some remarks. First, the determination of the halo parameters $\rho_s$ and $r_s$ is essentially unaffected by the presence of the central spike. Indeed, Eq.~\eqref{eq:menc} gives $M_{\rm sp}(R_{\rm sp}) \sim10^6\,\text{M}_\odot$, which is negligible compared with the enclosed halo mass $M_{60}$ used in Eq.~\eqref{eq:normcond}. 
Second, baryonic matter may contribute significantly to the gravitational potential in the central regions of the Milky Way, modifying Eq.~\eqref{eq:Phi}. However, sufficiently close to the SMBH, its gravitational potential strongly dominates. Since our amplification estimate is primarily sensitive to this inner region, we neglect the baryonic contribution in the present analytical treatment.
Finally, a caveat is in order. In this section, we have derived the radial velocity dispersion $\sigma_r$ and identified it with the characteristic velocity dispersion $v_0$ entering the MB distribution in Eq.~\eqref{eq:favir}. However, this distribution does not, in general, describe the equilibrium PSD of an isotropic, virialized DM spike. In the following subsection, we examine this distinction more closely and show why the MB ansatz nevertheless provides a reasonable approximation for our purposes.

\subsection{Isotropic phase-space distribution}\label{app:isotr}
We now consider an isotropic, stationary collisionless distribution in the gravitational potential of a central SMBH. For analytical simplicity, we focus on the inner spike, where the potential is dominated by the SMBH and the DM density approximately follows a power law. According to Jeans' theorem, a stationary solution of the collisionless Boltzmann equation can be expressed in terms of integrals of motion~\cite{Binney:1988}. For a spherically symmetric system with an isotropic velocity distribution, as the one we are focusing on here, the PSD depends on the phase-space coordinates only through
\begin{equation}
    \mathcal{E} \equiv \Psi(r) - \frac{v^2}{2}, \qquad \Psi(r) = -\Phi(r) = \frac{GM_\text{BH}}{r} = \frac{1}{4}\left(\frac{r}{\tilde R}\right)^{-1},
    \label{eq:ppr}
\end{equation}
where we have neglected the subdominant DM contribution and chosen the sign definition in such a way that bound orbits correspond to $\mathcal{E} \geq 0$.
Thus, the axion number density in Eq.~\eqref{eq:dens} may be rewritten as 
\begin{equation}
    n_a = \frac{m_a^3}{2\pi^2}\int_0^{\sqrt{2\Psi}}dv~v^2 f_a(\mathcal{E}).
    \label{eq:naE}
\end{equation}
For an isotropic distribution, the PSD can be reconstructed from the density profile using Eddington's inversion formula~\cite{Binney:1988} :
\begin{equation}
    \begin{split}
        f_a(\mathcal{E}) = &\,\frac{\sqrt{8}\pi}{m_a^3} \frac{d}{d\mathcal{E}}\int_0^\mathcal{E} \frac{d\psi}{\sqrt{\mathcal{E}- \psi} } \frac{dn_a}{d\psi}\\
        =&\, n_a  \frac{(2\pi)^{3/2}}{m_a^3} \frac{\Gamma\left(\gamma_\text{sp} +1 \right)}{\Gamma\left(\gamma_\text{sp} -\frac{1}{2}\right)} \frac{1}{\Psi^{3/2}}\left(1-\frac{v^2}{2\Psi}\right)^{\gamma_\text{sp}-\frac{3}{2}}\Theta \left(2\Psi- v^2\right),
    \label{eq:stsol}
    \end{split}
\end{equation}
where we used the definition of $\Psi$ to rewrite the axion number density within the spike as $n_a = n_a^0(4\Psi)^{\gamma_\text{sp}}$. The normalization can be easily verified by substituting Eq.~\eqref{eq:stsol} back into Eq.~\eqref{eq:naE}.
The second moment of this distribution reads: 
\begin{equation}
    \langle v^2 \rangle = \frac{\int d^3 v~ v^2 f_a(\mathcal{E})}{\int d^3 v~  f_a(\mathcal{E})}  = 3\frac{\Psi}{\gamma_\text{sp} + 1}.
\end{equation}
The requirement of isotropy then implies
\begin{equation}
    \langle v^2_r \rangle = \frac{\langle v^2 \rangle }{3} = \frac{\Psi}{\gamma_\text{sp} + 1},
\end{equation}
which is indeed exactly equal to the radial velocity dispersion computed from the Jeans equation in Eq.~\eqref{eq:disphier}, upon substituting $\Psi$ with the expression in Eq.~\eqref{eq:ppr}.

We can now compare this distribution with the MB ansatz employed in the main text. Although the MB distribution does not generally represent a collisionless equilibrium in the gravitational potential of the SMBH,~\footnote{It instead corresponds to the underlying distribution for an isothermal sphere density profile, provided the velocity dispersion is radius-independent~\cite{Gondolo_1999}.} its second moment is
\begin{equation}
    \langle v^2\rangle_\text{MB} = 3~v_0^2. 
\end{equation}
Therefore, provided we choose $v_0 \sim \sigma_r$, as mentioned at the end of the previous section, the MB distribution has the same second moment as the distribution in Eq.~\eqref{eq:stsol}. This motivates our identification of $v_0$ with the radial velocity dispersion $\sigma_r$ and suggests that, despite their different functional forms, the two distributions should yield similar estimates of the photon amplification kernel. Indeed, using Eq.~\eqref{eq:stsol} and following the same steps as in Appendix~\ref{sec:gen}, the kernel at the center of the resonance band becomes
\begin{equation}\label{eq:ak}
    K(\vec{p}_1,\lambda) = \frac{1}{4}\sqrt{\frac{\pi}{2}}\frac{\Gamma(\gamma_\text{sp} +1)}{\Gamma\left(\gamma_\text{sp} + \frac{1}{2}\right)} \frac{1}{\sqrt{\gamma_\text{sp} + 1}}\frac{g_{a\gamma}^2 n_a(\lambda)}{v_0(\lambda)},
\end{equation}
where we have used $\Psi = \sigma_r^2 (\gamma_\text{sp} + 1) \sim v_0^2(\gamma_\text{sp} + 1)$. Thus, the two distributions yield very similar kernels, with the numerical prefactor differing by approximately $12\%$ for our benchmark. In particular, both reproduce the same characteristic scaling with $g_{a\gamma\gamma}^2$, $n_a$, and the inverse velocity dispersion. This supports the use of the simpler MB ansatz for our
analytical estimates and is consistent with the weak dependence on the detailed velocity distribution discussed in the companion paper~\cite{Smarra:2026oxa}. 

Nevertheless, an important caveat must be emphasized. Even a modest difference in the kernel can have a significant impact on the final photon signal when the amplification is exponential. Indeed, a relative change in the growth exponent may translate into a much larger relative change in the amplified PSD after several e-folds. By contrast, the impact on the inferred bounds on $g_{a\gamma\gamma}$ in the absence of a signal is typically milder. Schematically, if the predicted signal scales as $f_{\rm pred}\propto e^{Cg_{a\gamma\gamma}^2}$ and an experiment is sensitive to a threshold $f_{\rm exp}$, the coupling that can be accessed scales as $g_{a\gamma\gamma}^{\rm lim} \propto C^{-1/2}$ up to the logarithmic dependence on the experimental threshold. Consequently, an order-unity change in the kernel normalization produces a comparatively modest change in the coupling reach, although the predicted signal strength and signal-to-noise ratio may be considerably affected. In the present work, we already adopt several  idealizations, including the assumed spike density profile, the neglect of gravitational effects on photon propagation, and the simplified description of the underlying axion PSD. A fully quantitative prediction would require these ingredients to be modeled consistently. Our primary aim is instead to establish the physical framework and explore the conditions under which stimulated axion decay can become relevant.

We conclude with a further qualification concerning the distribution in Eq.~\eqref{eq:stsol}. Although it provides a stationary isotropic solution for a power-law density profile in a Keplerian potential, it should not be identified with the exact distribution obtained through the adiabatic formation of a GS spike.
Indeed, the GS construction starts from an initial DM halo in the absence of the central SMBH and follows its evolution as the SMBH grows adiabatically. The appropriate procedure is therefore to determine the initial PSD and map it into the final potential using the conserved orbital invariants.
Indeed, during the adiabatic growth of a central BH, the gravitational potential evolves in time, and the particle energy is therefore not conserved. Instead, spherical symmetry guarantees the conservation of angular momentum, while the radial action remains an adiabatic invariant. Consequently, even if the initial halo is described by an isotropic distribution depending only on the particle energy, the final distribution can acquire an explicit dependence on angular momentum and need not remain isotropic. The isotropic distribution obtained through Eddington's inversion should therefore not be exactly identified with the PSD resulting from the adiabatic formation of a DM spike.
We leave such a precise investigation for future work. For the exploratory purposes of the present study, we retain the MB approximation, whose agreement with the isotropic stationary benchmark provides a useful indication of the accuracy of our treatment.

\section{Approximate treatment of axion backreaction}\label{app:back}
In this Appendix, we provide the details underlying the approximations adopted in Sec.~\ref{sec:back}. We begin by defining the following integral: 
\begin{equation}
    \mathcal{I} \equiv \frac{1}{4m_a}\int d\Pi_b d\Pi_c (2\pi)^4 \delta^4(p_a - p_b - p_c )|\mathcal{M}_0|^2f_a(\vec{p}_a)\tilde f_\gamma(\vec{p}_b).
    \label{eq:dom1}
\end{equation}
In the non-relativistic limit $|\vec p_a|\ll m_a$, using the squared matrix element in Eq.~\eqref{eq:ME} and the energy-conserving $\delta$-function -- which fixes the photon momentum to $|\vec{p}_b| \sim m_a/2 $ at leading order -- we find
\begin{equation}\label{eq:dom2}
    \mathcal{I} \sim \frac{f_a(\vec{p}_a)}{64}\frac{g_{a\gamma\gamma}^2 m_a^3}{(2\pi)^2} \int d\Omega_b \,\tilde f_\gamma(\vec{p}_b),
\end{equation}
Recalling the axion decay rate in Eq.~\eqref{eq:gamma}, we can therefore rewrite Eq.~\eqref{eq:fas} as
\begin{equation}
     \frac{\partial f_a(\vec{p}_a)}{\partial t} = -f_a(\vec{p}_a) \Gamma_a\left[\left(1 + 2f_0\right) + 2\times \frac{ \int d\Omega_b \,\tilde f_\gamma(\vec{p}_b)}{4\pi}\right].
     \label{eq:appdfa}
\end{equation}
where we have leveraged the symmetry under $\vec{p}_b \leftrightarrow \vec{p}_c$ of Eq.~\eqref{eq:fas}.
This expression highlights the dependence of the axion depletion rate on the local photon PSD, averaged over the photon propagation direction.
Integrating Eq.~\eqref{eq:appdfa} over the axion phase space, as in Eq.~\eqref{eq:dens}, we obtain the corresponding evolution equation for the axion number density. Combining this result with the expression for the photon enhancement in Eq.~\eqref{eq:fgbar}, and using the MB kernel evaluated at the center of the resonance in Eq.~\eqref{eq:kfin}, the system becomes
\begin{equation}\label{eq:syst}
    \begin{split}
        \frac{\partial n_a(r, t)}{\partial t} =& -n_a(r,t) \Gamma_a\left[\left(1 + 2f_0\right) + 2\times \frac{ \int d\Omega_b \,\tilde f_\gamma(\vec{p}_b, r,  t)}{4\pi}\right]\\
        \tilde f_\gamma( \vec{p}_b,  r, t)  =& \,(1 + 2f_0)\left\{ \exp\left(\frac{\sqrt{2\pi}}{8} g_{a\gamma\gamma}^2\int_{0}^{t-t_i}d\nu ~\frac{n_a(r(\nu), t(\nu))}{v_0(r(\nu),t(\nu))} \right) -1\right\}.
    \end{split}
\end{equation}
Notice that both equations are evaluated at the same spacetime point $(r,t)$. However, while the axion density evolves locally, the photon PSD depends on the evolving axion density integrated along the trajectory, which we define in analogy to Eq.~\eqref{eq:trajcomp2}. The initial axion density is specified by the spike profile in Eq.~\eqref{eq:rhosp}, while its subsequent evolution is determined by the coupled system in Eq.~\eqref{eq:syst}. 

The main difficulty in solving this system lies in the angular integral appearing in the axion depletion equation. Indeed, at a given position $( r, t)$, photons arriving from different directions have generally propagated through regions with different axion densities, and therefore experienced different degrees of amplification.
To obtain a tractable analytical estimate, we approximate the angular integral by separating the contributions of photons
originating from the vicinity of the SMBH from those arriving from the remaining directions:
\begin{equation}
    \int d\Omega_b ~\tilde f_\gamma(\vec{p}_b, r, t) \sim  \tilde f_\gamma^\text{out}(\vec{p}_1, r,  t) \left(\frac{\tilde R}{ r}\right)^2 + \tilde f_\gamma^\text{in}(-\vec{p}_1,  r, t) \left[4\pi -\left(\frac{\tilde R}{ r}\right)^2\right].
    \label{eq:domapp}
\end{equation}
The first contribution accounts for photons originating from the innermost region of the spike, close to the SMBH. As seen from
a distance $ r$, this region subtends a solid angle of order $(\tilde R/ r)^2$. Although restricted to a small angular region, these photons can experience substantial exponential amplification, since their trajectories sample the highest axion densities near the SMBH. We refer to these as \textit{outgoing} photons and approximate their enhancement by that of the radially outgoing solution in Eq.~\eqref{eq:spikef}.
The second contribution accounts for photons arriving from the remaining directions, whose trajectories generally sample less dense regions of the spike. For simplicity, we approximate their enhancement by that of a radially ingoing photon, which can be computed by appropriately flipping the propagation direction of the trajectory in Eq.~\eqref{eq:trajcomp2}. This approximation does not imply that all these photons are actually propagating inward. Rather, we use the radially ingoing solution as a representative estimate of their amplification. Although different trajectories can lead to different enhancement factors, this prescription allows us to distinguish the strongly amplified photons originating near the SMBH from the broader photon population, without resolving the full angular dependence of the PSD.

The approximation in Eq.~\eqref{eq:domapp} is admittedly qualitative, as it neglects the detailed angular dependence of the photon amplification. In particular, it may become inaccurate very close to the SMBH, where the innermost region of the spike subtends a non-negligible solid angle. At larger distances, however, the most strongly amplified photons can occupy an extremely narrow angular region, making their contribution difficult to resolve numerically. For instance, the solid angle subtended by the inner cutoff of the spike as seen from Earth is of order
\begin{equation}
    d\Omega = \left(\frac{\tilde R}{R_\odot}\right)^2 \sim  10^{-20}.
    \label{eq:dO}
\end{equation}
This motivates the use of the approximation in Eq.~\eqref{eq:domapp}, which avoids the need to numerically resolve such extremely small angular scales.

\section{Photon flux density at Earth}\label{app:spectral}

We compute the flux density of photons reaching Earth. The specific intensity is directly related to the photon PSD through
\begin{equation}
    I_\nu(\Omega,t)  =4\pi\nu^3\left[f_0(\nu)+\tilde f_\gamma(\nu,\Omega,t)\big|_{R_\odot}  \right],
    \label{eq:los}
\end{equation}
where we have used $E_\gamma=2\pi\nu$ and included the two photon polarizations. Here, $\tilde f_\gamma$ is obtained by integrating the photon Boltzmann equation along the trajectory reaching the observer.
The flux density received by a telescope with beam $B(\Omega)$ is
\begin{equation}
    S_\nu(t)=\int d\Omega\,B(\Omega)\,I_\nu(\Omega,t).
    \label{eq:Snu}
\end{equation}
Substituting Eq.~\eqref{eq:los}, we obtain
\begin{equation}
    S_\nu(t)=4\pi\nu^3\int d\Omega\,B(\Omega) \left[f_0(\nu)+\tilde f_\gamma(\nu,\Omega,t)\big|_{ R_\odot}\right].
    \label{eq:Stot}
\end{equation}
The first term is the diffuse sky background,
\begin{equation}
    S_\nu^{\rm bkg}=4\pi\nu^3f_0(\nu)\,\Omega_B,
\end{equation}
where $\Omega_B$ is the telescope beam solid angle, and we have assumed a uniform background.
In the second term, we distinguish two kinds of lines of sight. On those that cross the inner region of the spike, $\tilde f_\gamma$ is exponentially enhanced, and
\begin{equation}
    S_\nu^{\rm enh}(t)\sim4\pi\nu^3\,\tilde f_\gamma(\nu,d,t)\,\left(\frac{\tilde R}{d}\right)^2.
    \label{eq:enh}
\end{equation}
Here $d$ is the distance to the BH and $R_{\rm in}$ is the inner radius of the spike. We have taken $\tilde f_\gamma$ to be uniform over a circular angular region of radius $R_{\rm in}/d$, assuming that the telescope beam covers this region. 
On lines of sight that pass far from the BH, the gain exponent is small, and Eq.~\eqref{eq:fgsollambda} reduces to
$\tilde f_\gamma=(1+2f_0)\int dl\,K$.
This is the case for almost the entire spike, whose radius $R_{\rm sp}$ is many orders of magnitude larger than $\tilde R$.
Using Eqs.~\eqref{eq:kfrequency} and~\eqref{eq:kfin}, the kernel can be written as
\begin{equation}
    K(\nu,l)=     \frac{4\pi\Gamma_a n_a(l)}{m_a^2}\, \phi(\nu,l), \qquad
    \phi(\nu,l)= \frac{1}{\sqrt{2\pi}\nu_\gamma v_0(l)}\exp\left[
    -\frac{(\nu-\nu_\gamma)^2}{2\nu_\gamma^2v_0^2(l)}\right],
\label{eq:Knu}
\end{equation}
where $\nu_\gamma=m_a/(4\pi)$. Substituting into Eq.~\eqref{eq:Stot}, and using $\nu\sim\nu_\gamma$, we obtain the spontaneous decay contribution plus the decay stimulated by the background:
\begin{equation}
    S_\nu^{\rm decay} =\frac{\Gamma_a}{4\pi} \int d\Omega\,B(\Omega)
    \int_0^\infty dl\, \rho_a(l)\, \left[1+2f_0(\nu,l,\Omega)\right]
    \phi(\nu,l).
\end{equation}
Finally, the flux density averaged over the instrument's resolution element is obtained by convolving $S_\nu$ with the instrumental line spread function (LSF), which we take to be a Gaussian of width $\sigma_d$. The background $f_0(\nu)$ is typically smooth over the LSF, while the decay and enhancement terms are spectral lines. Approximating their profiles as Gaussians of width $\Delta\nu$, the convolution broadens them to a width $(\Delta\nu^2+\sigma_d^2)^{1/2}$.

\bibliography{biblio}
\end{document}